# When Asking Becomes Scarce: Participation, Trust, and Governance in Online Knowledge Communities after Generative AI

CHING CHRISTIE PANG, Hong Kong University of Science and Technology, China
YUK HANG TSUI, Hong Kong University of Science and Technology, China
XUETONG WANG, Hong Kong University of Science and Technology, China
PAN HUI, Hong Kong University of Science and Technology (Guangzhou), China

Online knowledge communities operate as a public good in which members answer strangers’ questions without direct reciprocity, sustained by intrinsic enjoyment, generalized exchange, and reputation. With instant chatbot answers now a prompt away, prior work has documented post-ChatGPT question drops and rising query complexity on technical sites like Stack Overflow. Nonetheless, how diverse community archetypes adapt to this disruption — across participation, remaining human labor, and governance — remains underexplored. We address this gap through a mixed-methods study combining interrupted time series analyses across 19 Reddit communities spanning five archetypes, survey (N=172), and 13 interviews. Our findings reveal that asking declined along archetype lines whereas reply depth held or intensified: posts fell in Content Generation, Topical Q&A, and Social Support communities, while remaining Q&A posts surprisingly drew 27% more replies. Members routed routine queries to AI yet reserved questions needing citations, context, or accountability for peers, noting that well-formed questions have become scarcer than answers. Meanwhile, volunteer moderators sustaining this generalized reciprocity were consulted on platform AI trials without the option to refuse, undermining collective stewardship. These results then reframe well-crafted inquiry as the scarce contribution of the AI era and inform ADAPT, a design agenda for human knowledge stewardship.

CCS Concepts: • **Human-centered computing** → *Empirical studies in HCI*; **Empirical studies in collaborative and social computing**; **Computer supported cooperative work**; *Collaborative and social computing theory, concepts and paradigms*.

Additional Key Words and Phrases: online knowledge communities; generative AI; asking and answering; community archetypes; interrupted time series; trust; moderation; knowledge stewardship

**ACM Reference Format:**
Ching Christie Pang, Yuk Hang Tsui, Xuetong Wang, and Pan Hui. 2027. When Asking Becomes Scarce: Participation, Trust, and Governance in Online Knowledge Communities after Generative AI. *Proc. ACM Hum.-Comput. Interact.* 11, CSCW (December 2027), 39 pages. https://doi.org/10.1145/nnnnnnn.nnnnnnn

## 1 Introduction

Online knowledge communities (OKCs), where people ask questions, answer them, debate, share experience, and support one another, are a public good built without direct reciprocity: members answer strangers’ questions to help others and to build a reputation [34, 69]. Their archives also supplied much of the text on which generative AI systems were trained [6, 26]. Yet, members nowadays increasingly turn to chatbots for instant answers, drawing research attention to declining participation and the future of collaborative knowledge work. Stack Overflow’s new

Authors’ Contact Information: Ching Christie Pang, ccpangaa@connect.ust.hk, Hong Kong University of Science and Technology, Hong Kong SAR, China; Yuk Hang Tsui, yhtsui@connect.ust.hk, Hong Kong University of Science and Technology, Hong Kong SAR, China; Xuetong Wang, xwangdd@connect.ust.hk, Hong Kong University of Science and Technology, Hong Kong SAR, China; Pan Hui, Hong Kong University of Science and Technology (Guangzhou), Guangzhou, China, panhui@ust.hk.

question volume fell 76.5%, from 108,563 in November 2022 to 25,566 by December 2024,[1] and causal studies attribute part of this decline to generative AI [11, 16, 49]. Fewer questions mean fewer answers written down for the next person and for future AI systems. Volunteers who maintain these communities have also contested how platforms use their work, in the 2023 Stack Exchange moderation strike[2] [70] and in reactions to the 2024 licensing agreement with OpenAI [17].

Most of this evidence, however, captures a single functional model and a single metric: Stack Overflow is engineered for precise, answerable programming questions [38], and studies of its post-ChatGPT decline primarily track aggregate question volume [11, 16, 49]. Yet online knowledge communities encompass far broader epistemic and social practices. People turn to *r/ChangeMyView* to test their beliefs against counterarguments, to *r/Anxiety* for solidarity grounded in lived experience, and to city subreddits for situated local advice. Since these spaces differ fundamentally in how knowledge is produced, validated, and shared, evaluating generative AI’s impact across the wider ecosystem requires accounting for community diversity rather than extrapolating from technical Q&A alone. Prinster et al. [48] provide an analytical starting point by categorizing online communities into five functional *archetypes*: Topical Q&A, Learning and Perspective Broadening, Social Support, Content Generation, and Affiliation with an Entity. While chatbots readily absorb routine factual queries, how their widespread adoption disrupts voluntary exchange across these diverse archetypes — altering the balance between asking and answering, shifting where members place trust, and straining volunteer governance—remains unknown.

This research centers on an overarching question: *when instant AI answers reduce the need to ask strangers for help, how does voluntary knowledge exchange adapt across online communities, and what is required to sustain human stewardship of the commons?* We investigate this inquiry through three research questions:

- **RQ1:** To what extent have asking, answering, and discussion depth shifted across and within OKC archetypes amid the proliferation of generative AI?
- **RQ2:** How do members negotiate the division of labor between AI and human peers, and in what ways do trust and community roles shape those boundaries in knowledge exchange?
- **RQ3:** How do members and volunteer moderators respond to platform-imposed AI decisions, and what socio-technical mechanisms are needed to sustain knowledge stewardship?

To address these questions, we employed a convergent mixed-methods design that progressed from macro-level behavioral patterns to micro-level boundary negotiation and forward-looking governance, triangulating across three complementary data sources. For **RQ1**, we conducted an interrupted time series (ITS) analysis of monthly posts and comments (2017–2025) across 19 Reddit communities spanning five archetypes (three to four per archetype) to isolate structural shifts in asking and answering. For **RQ2**, we paired a cross-platform survey ($N = 172$) with semi-structured interviews ($n = 13$) of members and moderators to examine how individuals drew boundaries between AI tools and human peers. For **RQ3**, we synthesized our survey, interviews, and public platform documentation to trace community governance responses and ground our design agenda.

Our findings reveal a clear split in participation: *asking* declined sharply along archetype lines, whereas *answering* held steady. Specifically, initiating posts fell in Content Generation (−45%), Topical Q&A (−40%), and Social Support (−32%) communities while remaining stable in debate and local spaces. Surprisingly, remaining posts in Topical Q&A communities attracted 27% more replies per post. Our survey and interview findings help explain both trends: members routinely offloaded straightforward queries to chatbots while reserving questions that demanded verifiable citations, situated context, or human accountability for peers. Consistently, our survey uncovered a sharp within-subject trust gap: members trusted AI answers in private use ($M = 4.25$) significantly more than AI-generated content inside Q&A communities ($M = 3.27$, $p < .001$)—a gap largest among daily AI users. Results also show that AI lowered the barrier to answering: fewer members felt compelled to say “I don’t know,” instead drawing on AI to help craft responses to community questions. Consequently, veteran members noted that well-formed questions had become scarcer than answers, describing the ability to ask well in the AI era as a human “superpower.” Meanwhile, at the governance level, the volunteer moderators whose unpaid labor sustains generalized reciprocity and community trust reported being consulted on platform-imposed AI trials without the authority to refuse or alter them. In aggregate, these findings show that generative AI inverts the traditional scarcity of online knowledge communities. Answers are now abundant, whereas well-crafted human questions, verified trust, and autonomous stewardship have become the true bottlenecks. To address this shift, we translate our findings into a design agenda for sustaining human-centered communities in the AI era.

[1] Monthly new-question counts aggregated from public Stack Overflow site analytics: https://gist.github.com/hopeseekr/f522e380e35745bd5bdc3269a9f0b132

[2] “Moderation Strike: Stack Overflow, Inc. cannot consistently ignore, mistreat, and malign its volunteers,” June 2023: https://meta.stackexchange.com/questions/389811/

This paper makes four contributions to CSCW and HCI research on online knowledge communities. First, across 19 communities, we demonstrate that community archetype predicts post-ChatGPT declines in *asking* rather than *answering*, while showing methodologically how baselines anchored in pandemic-era traffic distort causal estimates. Second, we identify well-formed *asking*, rather than answering, as the newly scarce contribution in AI-era communities, where fewer incoming questions elicit deeper, more concentrated peer discussion. Third, we unpack the trust asymmetries and role-based norms governing how members partition routine retrieval for chatbots from context-dependent, accountable inquiry for human peers. Finally, we introduce **ADAPT**, a five-principle design agenda outlining how CSCW and HCI researchers and platform designers can safeguard volunteer governance and sustain human-centered knowledge stewardship.

## 2 Related Work

### 2.1 Online Knowledge Communities Depend on Asking and Answering

We use the term *online knowledge community* (OKC) to refer to an online space whose members exchange, evaluate, or maintain information and experiential insights that others can reuse, building on Preece’s account of communities organized around shared purpose and Kraut and Resnick’s framing of member contributions as the core resource communities must elicit [33, 46]. Across platforms, OKCs vary along a spectrum of knowledge durability. For instance, Stack Exchange sites prune duplicate queries and promote accepted answers into a reusable archive [38], whereas discussion- and support-oriented subreddits prioritize timely, conversational exchanges. Under this definition, OKCs encompass not only technical Q&A repositories, but also peer-support spaces grounded in lived experience. Understanding how these communities function requires examining the exchange dynamics that generate contributions, the roles that organize participation, and the metrics that capture community health.

At their core, OKCs operate as public goods sustained by generalized reciprocity, wherein members answer strangers’ questions without expecting direct return, motivated by intrinsic enjoyment, learning, and professional reputation [34, 69]. Yet sustaining this exchange depends on a steady supply of well-formed questions. Adamic et al. [1] showed that Yahoo Answers thrived because a broad base of askers met peers with specialized knowledge, with distinct topical categories favoring either factual answers or open-ended discussion. Crucially, asking is itself socially and cognitively demanding: people turn to human peers when they seek trusted perspectives or subjective judgment [42]; how a question is framed strongly shapes whether it receives an answer [12]; and fear of harsh criticism deters many members, particularly women, from posting on sites like Stack Overflow [19]. A healthy knowledge commons, therefore, relies on askers as much as answerers, yet asking also carries an upfront vulnerability, exposing knowledge gaps to public scrutiny, that private AI tools now allow members to bypass.

Within this aforementioned knowledge exchange, participation is highly stratified across distinct community roles. Contribution volumes typically follow a power-law distribution [10], and a small group of “power users” anchors activity [9, 45]. Prior role research depicts this stratification through recurring behavioral positions, such as answer-person and discussion-person patterns [22], as well as developmental progressions from peripheral reader to active contributor and community leader [47]. Our survey and interview categories (content users, creators, commenters, and moderators) capture members’ self-reported positions along this progression.

As distinct roles sustain different facets of community life, community health is inherently multidimensional. Cunha et al. [15] demonstrate that growth, retention, survival, and activity volume are largely uncorrelated across Reddit communities, motivating our decision to model asking and answering separately rather than relying on aggregate traffic. Moreover, single-site case studies can obscure broader ecosystem dynamics: Halfaker et al. [25] traced Wikipedia’s long-term editor decline to the formalization of its governance norms, while TeBlunthuis et al. [62] showed that such single-community findings must be tested across many comparable communities, a comparative multi-community approach we adopt here. Finally, since members distribute their participation across overlapping spaces when no single group meets all their needs [61, 72], declines in one community may reflect cross-platform or cross-community migration rather than uniform abandonment. That said, evaluating how a new technology reshapes OKCs requires tracking asking and answering separately across diverse community archetypes and member roles, rather than extrapolating from aggregate traffic on a single Q&A site.

## 2.2 Community Archetypes

Communities form around distinct social logics and interactional norms. McMillan and Chavis conceptualize a sense of community through four dimensions: membership, influence, fulfillment of needs, and shared emotional connection [41]. Extending this lens to online platforms, Prinster et al. showed that Reddit users derive their sense of virtual community from different core activities across subreddits; drawing on interviews with 21 researchers and 608 survey responses across 12 subreddits, they proposed five *community archetypes*, each characterized by distinct roles and content patterns [48]. In *Topical Q&A*, novices pose domain-specific questions and experienced members provide answers. In *Learning and Perspective Broadening*, posts introduce news, publications, personal stories, or open questions, while comments elaborate on or debate those perspectives. In *Social Support*, members share personal struggles or experiences and receive empathy and validation in replies. In *Content Generation*, contributors produce creative artifacts in the community’s signature style, such as specialized humor or visual media. Finally, in *Affiliation with an Entity*, participation centers on shared attachment to a geographic place, organization, or media property.

To operationalize this taxonomy in our study, we account for both conceptual overlap and differential exposure to generative AI. Prinster et al. note that boundaries between archetypes are fuzzy, often assigning individual subreddits two or three labels and framing the typology as a guide for research design [48]. Following this guidance, we assign each sampled community a *primary* archetype using explicit classification criteria (see Section 3.1.2). This structural classification also yields a clear theoretical prediction. Labor-economics models demonstrate that routine, codifiable tasks are the most susceptible to automation [4, 20]; by analogy, communities whose primary function centers on answering well-specified queries or producing stylized content should face greater substitution pressure from generative AI than spaces anchored in local affiliation, lived empathy, or open-ended debate. We thereby test whether post-ChatGPT participation shifts diverge systematically across these five archetypes.

## 2.3 Generative AI and Online Communities

Research on generative AI and online communities has developed along three main lines: behavioral displacement in technical Q&A, emerging shifts in creative and support spaces, and community-level AI governance. Within the first strand, the largest body of causal evidence centers on Stack Overflow. Burtch et al. [11] used synthetic control methods to document sharp declines in Stack Overflow visits and question volume after ChatGPT’s release, finding no corresponding drop in Reddit developer communities and attributing this divergence to Reddit’s stronger social ties. Similarly, Quinn and Gutt [49] reported an 18.2% decline in question posting concentrated among casual users as committed contributors shifted toward more complex queries, while del Rio-Chanona et al. [16] observed a 25% activity reduction within six months relative to platforms where ChatGPT access was restricted. Complementing these volume studies, Kabir et al. [30] found that 52% of ChatGPT answers to Stack Overflow questions contained errors, yet users still preferred them 35% of the time due to their authoritative tone. At heart, these studies primarily track question volume and answer quality on a single technical site; whether answering and discussion depth shift in parallel, and how these dynamics play out across broader community archetypes, remains open.

Beyond technical Q&A, empirical evidence on how generative AI reshapes everyday community participation remains sparse. Wagner and Jiang [65] theorize that Wikipedia faces “double disintermediation,” wherein AI satisfies readers directly while human contributors withdraw. In online health communities, prior work largely examines purpose-built AI tools that provide continuous availability [57] or assist peers in drafting empathetic replies [56, 67], whereas studies of creative communities show that generative imagery has disrupted engagement patterns [23] and contested shared definitions of “art” [55]. Meanwhile, prior CSCW design research has begun exploring how chatbots might reinforce rather than replace community ties: Wang et al. introduced “Community-Enriched AI,” embedding user-generated posts and social features from Kaggle alongside LLM answers to boost learners’ trust and community engagement [66].

Communities have also responded with their own rules. Subreddit rules vary in content and enforcement [13, 18]; rules on AI-generated content concentrate in art- and celebrity-focused subreddits [36], and moderators who enforce them rely on slow, error-prone heuristics [37]. The labor behind such governance, and conflict between communities and their host platforms, are established CSCW topics: Matias described volunteer moderation as civic labor [40] and the 2015 Reddit blackout as collective action against a platform operator [39], and Seering argues for research that supports community self-moderation [53]. On Stack Exchange, the 2023 moderator strike followed a long deterioration in the community–platform relationship, with the platform’s AI policy as the trigger [51, 70]. We extend this work to moderators’ experience of platform-initiated AI trials.

# 3 Methodology

To investigate how generative AI reshapes participation, trust, and governance in online knowledge communities, we conducted a mixed-methods study combining behavioral modeling with survey and interview insights. To address **RQ1**, we used interrupted time series models to analyze longitudinal posting and commenting activity across 19 Reddit communities spanning five archetypes (see Section 3.1) supplemented by self-reported participation measures from the survey and interviews. To address **RQ2** and **RQ3**, we conducted surveys (Section 3.2) and semi-structured interviews (Section 3.3) with community members and volunteer moderators.

We combined these sources via a complementarity strategy: unobtrusive Reddit activity data captured community-level shifts, whereas surveys and interviews illuminated the trust, role, and governance mechanisms driving them. Since participants were primarily active in multi-platform OKCs, we use the collected data and their perspectives to explain these behavioral patterns. Finally, we outline ethics and positionality in Section 3.4 and our institutional review board (IRB) approved all procedures.

## 3.1 Community Activity Analysis

*3.1.1 Selecting Communities.* To address RQ1 while minimizing confounding between community archetypes and platform-level differences, we constructed a single-platform panel of Reddit communities, including up to four subreddits per archetype. Unlike single-purpose platforms such as Stack Exchange, which is centered on question answering, or Wikipedia, which is organized around collaborative encyclopedia editing, Reddit supports all five archetypes within a shared technical and institutional infrastructure. Holding the platform constant therefore allows us to examine differences between archetypes while reducing the influence of interface variation, platform-specific data artifacts, and platform-wide shocks. This design follows population-level replication approaches in the study of peer production [62].

We wrote a selection and analysis protocol before collecting outcome data. For each archetype we listed five candidate subreddits in a fixed order and included the first four that were (1) public, English-language, not marked as adult content (Non-NFSW), and created before 2019; (2) stated a purpose matching one primary archetype; (3) averaged at least 300 submissions a month in 2020; and (4) had no month in 2020–2025 below 10% of their 2020 mean, apart from June 2023. Three candidates were excluded: r/TrueAskReddit for low volume, and r/Showerthoughts and r/Art for gaps in 2024–2025. The panel therefore has 19 communities, three of them in Content Generation (Appendix Table 6).

Two additional communities from our initial exploration appear outside the panel in Appendix G: UX Stack Exchange (UX.SE), which operates outside the selected platform Reddit, and r/photography, which lacks a unifying entity. We also omitted Wikipedia because its collaborative editing and self-governance fall outside Prinster et al.'s Content Generation archetype [48]. While these cross-platform cases informed our survey and interview design (covering Reddit, Stack Overflow, and Stack Exchange users), we restrict the RQ1 panel to Reddit to ensure cross-archetype comparability.

*3.1.2 Assigning Archetypes.* We assigned archetypes using the content patterns in Prinster et al.'s Table 4 [48], applied to each community's self-description and rules (e.g., r/learnprogramming: "a subreddit for all questions related to programming"). To check the assignments without any post-2022 outcome, we sampled up to 1,200 submissions per community from 2021 and computed the share of titles that ask a question, are written in the first person, or link to an image or external page (Supplementary Table S1). As the definitions predict, Topical Q&A communities had the most question titles (44%), Social Support the most first-person titles (39%), and Affiliation the most external links (35%). Several communities are mixed (57% of r/PoliticalDiscussion titles are questions), so each label denotes a community's primary pattern only. These indicators follow Prinster et al.'s suggestion to check, for example, whether a Q&A community's posts are formatted as questions [48].

*3.1.3 AI Exposure Across Communities.* ChatGPT's release gives all communities a common reference date, but their exposure to AI differed. Table 1 describes, for each community, the AI output most relevant to its main activity, the activity it would mainly affect, how members could encounter it, its timing, and what the community's current rules say about AI. We did not measure members'

AI use, so the table describes differences that the models do not separate from other community differences.

#### 3.1.4 *Data and Model.*

We retrieved monthly submission and comment counts for each subreddit from January 2017 to December 2025 via the Arctic Shift archive [3]. Submissions capture initiating contributions (questions, disclosures, arguments, or creative content), whereas comments capture peer responses, each indexed to the month posted. Their ratio, comments per post, measures how much community engagement each submission attracts, a metric Prinster et al. highlight as a key indicator of Q&A community health [48].

For each community and outcome measure, we fit a segmented regression to the log-transformed monthly count:

$$\log Y_t = \beta_0 + \beta_1 t + \beta_2 D_t + \beta_3 (t - T_0) D_t + \sum_m \gamma_m M_{mt} + \lambda C_t + \delta_1 P_t^{\text{Jun}} + \delta_2 P_t^{\text{Jul}} + \varepsilon_t \tag{1}$$

where $T_0$ denotes December 2022 (the first full month after ChatGPT’s release); $D_t = 1$ for $t \geq T_0$ and 0 otherwise; $M_{mt}$ are month-of-year fixed effects; $C_t$ marks the COVID-19 surge window (March 2020 to December 2021); and $P_t^{\text{Jun}}$ and $P_t^{\text{Jul}}$ control for the June and July 2023 protests over Reddit’s API pricing. We compute Newey–West standard errors with four lags to account for serial correlation [43]. Across posts, comments, and comments per post, we summarize each community’s shift at 24 months post-release as the percentage deviation from its pre-release trajectory, $\exp(\beta_2 + 24\beta_3) - 1$, alongside 95% confidence intervals.

We start the estimation window in 2017 rather than 2020 because a 2020–2022 baseline is distorted by pandemic traffic surges. Reddit activity spiked in 2020 and reverted by 2022; r/ChangeMyView, for example, averaged 3,521 monthly posts in 2020 and 2,062 in 2022, compared with roughly 2,600 in 2018 and 2019. Fitting a linear trend solely to 2020–2022 misinterprets this post-pandemic normalization as a secular decline, causing pre-release trends alone to strongly predict estimated post-AI shifts ($\rho = -.72$). Extending the baseline to 2017 with an explicit pandemic indicator reduced this artifactual correlation to $\rho = -.36$; we therefore adopt the 2017 baseline and report the original 2020 protocol baseline as a sensitivity check.

All estimates are temporal associations around ChatGPT’s release. Other events, a community’s own life cycle, and changes in Reddit’s overall traffic could produce the same pattern, so we also fit the model to eight large general-interest subreddits (r/pics, r/funny, r/aww, r/gaming, r/movies, r/todayilearned, r/worldnews, r/mildlyinteresting), listed before their data were retrieved, as a platform-wide comparison.

#### 3.1.5 *Testing Whether Archetype Groups the Changes.*

We tested the archetype comparison directly, using the 19 per-community estimates as data. The statistic is the ratio of between-archetype to within-archetype variance, and its permutation $p$-value is the share of 20,000 random reassignments of archetype labels that produce a ratio at least as large. We report the share of variance that archetype explains ($\eta^2$); random labels yield about .22. A one-sided test asks whether Topical Q&A communities lost more posts and gained more comments per post than the other archetypes. We repeated the tests with rank-based statistics, without r/HongKong, with pandemic months excluded, with 12-lag errors, with a November 2022 break, with a window ending in October 2024 (before the covert LLM experiment on r/ChangeMyView [27, 50]), and with the protocol baseline. The comments-per-post measure and the reference subreddits were added after the protocol. Code, the protocol, and the monthly series are provided as supplementary material.

### 3.2 Cross-Platform Survey

#### 3.2.1 *Survey Design.*

The survey captured what log data cannot: members’ own change in participation, their trust in AI, their view of AI content, and their preferences for sustaining communities.

Table 1. Summary of generative AI exposure, pathways, timing and events, and governance responses across the 19 panel subreddits (grouped by archetype) and two non-panel comparison communities.

| Communities | Modality and affected activity | Pathway | Timing and events | Governance response (current rules) |
| --- | --- | --- | --- | --- |
| **Topical Q&A:** r/learnprogramming, r/techsupport, r/AskHistorians, r/excel | Text answers, code, formulas; mainly initiating posts (questions) | Members ask a chatbot instead of posting; AI-drafted answers | ChatGPT, Nov. 2022 | r/learnprogramming bans AI-generated posts and comments; none stated for the other three |
| **Learning & Perspective:** r/changemyview, r/DebateReligion, r/philosophy, r/PoliticalDiscussion | Text arguments; both posts and responses | AI-drafted arguments; members test views with a chatbot instead of posting; undisclosed AI accounts | ChatGPT, Nov. 2022; covert LLM experiment on r/changemyview, Nov. 2024–Mar. 2025; U.S. elections, 2024 | r/DebateReligion bans AI-generated posts; r/philosophy bans AI-translated posts; r/changemyview forbids accusing others of using AI; none stated for r/PoliticalDiscussion |
| **Social Support:** r/Anxiety, r/depression, r/socialanxiety, r/stopdrinking | Conversational text; mainly responses (support replies) | Members seek support from a chatbot; AI-drafted replies | ChatGPT, Nov. 2022 | r/socialanxiety: “No AI”; none stated for the other three |
| **Content Generation:** r/WritingPrompts, r/itookapicture, r/Jokes | Stories and jokes (text), photographs (image); mainly initiating posts (content) | AI-generated stories, jokes, or images posted as content | Image generators public from mid-2022; ChatGPT, Nov. 2022 | r/WritingPrompts bans AI responses (rule announced December 2022); r/itookapicture requires evidence for AI accusations; none stated for r/Jokes |
| **Affiliation:** r/boston, r/toronto, r/london, r/HongKong | Text (local information); mainly initiating posts (local questions) | Members ask a chatbot for local information | ChatGPT, Nov. 2022; 2020 protests and national security law (r/HongKong) | None stated |
| **UX Stack Exchange** | Text answers; questions and answers | As above, plus a platform-run answer bot and the network’s Answer Assistant experiment | ChatGPT, Nov. 2022; 2023 moderator strike; answer-bot trial; Answer Assistant concluded 2025 [59]; 2024 OpenAI licensing agreement | AI and answer quality discussed on site meta [64] |
| **r/photography** | Images and text answers; both | AI imagery as a topic of discussion; chatbot answers to technique questions | Image generators public from mid-2022 | None stated |

*Note:* The June 2023 Reddit API protest affected all subreddits and is modeled. Evidence draws on tool release dates, the public records cited, and the rules themselves while members’ actual AI use was not measured. December 2022 serves as a common reference date for all communities, though exposure itself differed.

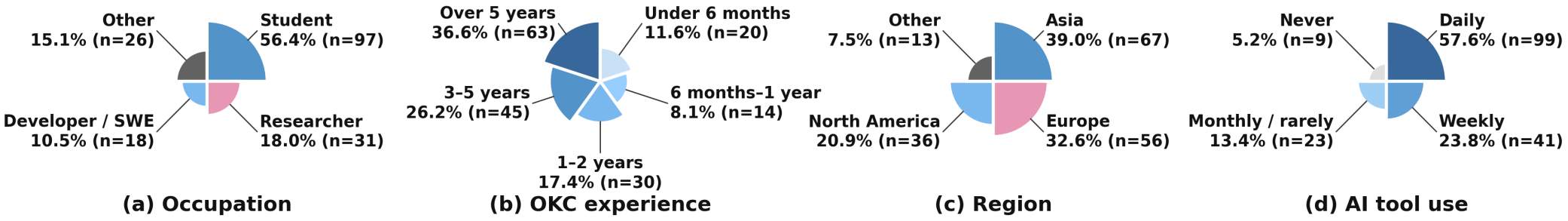

Fig. 1. Survey participant demographics ($N = 172$): (a) occupation, (b) experience with online knowledge communities, (c) region, and (d) AI tool use frequency. Wedge area is proportional to the share of respondents.

It comprised five blocks: (1) demographics and platform usage; (2) behavioral change relative to a self-defined pre-GenAI baseline (visit, answer, and creation frequency, five-point scale); (3) 17 researcher-developed attitude items (7-point Likert) on AI-generated content in community contexts, grounded in our computational findings and prior work [11, 30, 65]; (4) community health and sustainability strategy preferences (multi-select); and (5) a 12-item AI trust scale adapted from the validated Trust in Automation Scale [29], referents adjusted from “the system” to generative AI tools.

The survey was offered in English and Chinese (10–20 minutes). We included Chinese because large Chinese-language Q&A communities, such as Zhihu and CSDN, are rarely represented in CSCW studies of OKCs [68], and because the team could recruit in these communities and analyze responses in both languages.

#### 3.2.2 *Recruitment and Data Collection.*

We recruited active OKC users through purposive and convenience sampling across university networks (via campus posters, social media, and email invitations), online knowledge communities, and the SurveySwap platform, screening all respondents to verify active OKC participation. We distributed four questionnaire versions: two English versions circulated via university networks, English-language communities, and SurveySwap; an English version that additionally invited respondents to a follow-up interview; and a Chinese version circulated in Chinese-language knowledge communities and academic networks. Between August 2025 and April 2026 (with 93% of analyzed responses arriving by late November 2025), initial collection yielded 264 responses prior to quality filtering. We excluded 92 submissions that triggered one or more pre-specified quality flags: lacking consent ($n = 7$), completing in under 120 seconds ($n = 86$), providing contradictory quality ratings ($n = 59$), giving identical responses across all attitude items ($n = 13$), or leaving most core items ($n = 2$) or all demographic items ($n = 2$) blank. Removing these 92 submissions yielded a final analyzed sample of 172 responses.

Since fast-completion exclusions disproportionately removed Chinese-version submissions (median completion 67 seconds), the final sample is predominantly English-language. Meanwhile, our campus-centered outreach naturally attracted a high proportion of students and researchers (74%), who represent a core demographic of online knowledge communities (Appendix B details counts by version and criterion).

The 172 participants were mostly students (56.4%) and researchers (18.0%), followed by software developers or engineers (10.5%) and other roles (15.1%, most commonly practitioners). By community role, 77.3% were content users, 15.7% content creators, and 7.0% other, including moderators. Tenure ranged from under six months (11.6%) to over five years (36.6%); participants were based in Asia (39.0%), Europe (32.6%), North America (20.9%), and elsewhere (7.5%). Reddit was the most-used platform (74.4%), followed by Wikipedia (43.0%), Quora (29.1%), Stack Overflow (26.2%), and GitHub Discussions (23.3%), and most respondents used AI tools daily (57.6%) or weekly (23.8%) (Figure 1).

Table 2. Interview participants.

| ID | Role in OKC | Yrs. | Region | Frequency | Primary Platform(s) | AI Tools Used |
| --- | --- | --- | --- | --- | --- | --- |
| P1 | Viewer | 7 | Mainland China | 3–4×/wk | SO, Zhihu, CSDN | ChatGPT, Copilot |
| P2 | Viewer | 5 | Mainland China | 2×/wk | SO, CSDN, Douban | ChatGPT, DeepSeek |
| P3 | Creator | 10 | Hong Kong SAR | 7×/wk | Quora, SO, SE, Zhihu, Reddit | ChatGPT, Claude |
| P4 | Viewer | 5.5 | Mainland China | 3×/wk | SE, Douban | DeepSeek |
| P5 | Creator | 6 | Hong Kong SAR | 6×/wk | SO, Quora, Reddit | ChatGPT |
| P6 | Viewer | 4 | Singapore | 5×/wk | Reddit, SE | ChatGPT, Gemini |
| P7 | Commenter | 8 | India | 7×/wk | Reddit | ChatGPT |
| P8 | Viewer | 9 | Germany | 1×/wk | SO, Quora, Reddit | None |
| P9 | Viewer | 5 | India | 2×/wk | Reddit, Quora | ChatGPT |
| P10 | Moderator | 12 | United Kingdom | 5×/wk | SO, Reddit | Copilot |
| P11 | Creator | 11 | Canada | 7×/wk | Reddit, SE | None |
| P12 | Moderator | 13 | Australia | 7×/wk | SE, Reddit | ChatGPT |
| P13 | Moderator | 9 | Netherlands | 7×/wk | SO, SE | LLMs (professional only) |

*Note.* SO = Stack Overflow; SE = Stack Exchange; Yrs. = years of experience in OKCs; Frequency = self-reported visits per week.

*3.2.3 Survey Analysis.* Change in visiting, answering, and creation was measured as a signed difference score (post − pre) and tested with the two-sided Wilcoxon signed-rank test [14], with the rank-biserial correlation ($r_{\mathrm{rb}}$) as effect size [31]. The same test compared each participant’s trust in AI answers in general with their trust in AI content in Q&A communities. Daily ($n = 99$) and non-daily ($n = 73$) AI users were compared on eight attitude items with two-sided Mann–Whitney $U$ tests and Holm–Bonferroni and Benjamini–Hochberg adjustment [5]; these are observational group comparisons and do not test statistical moderation. Multi-select items are reported as proportions of the total count after merging Chinese- and English-language options. The same two coders coded the open-ended survey responses with the procedure used for the interviews (see Section 3.3). Analyses used Python 3.10 with *pandas*, *scipy*, and *statsmodels*.

## 3.3 Semi-Structured Interviews

*3.3.1 Recruitment and Participants.* We interviewed 13 participants between August 2025 and February 2026 and follow-up in October 2026. We recruited through the invitation at the end of the survey and through recruitment calls on Reddit, posted once a day as community rules allow, and on Zhihu. We did not post on Stack Overflow or Stack Exchange, whose rules do not permit recruitment posts. For moderators, we contacted over 50 from Stack Exchange sites and Q&A subreddits by email or LinkedIn. Five responded and three agreed to participate, a response rate consistent with documented barriers to moderator research [54]. We screened registrations with the survey items on role, platforms, experience, and AI use and included people with at least one year of active participation in an OKC. Participants received an honorarium of HKD 50–100 as an e-coupon or by PayPal.

Table 2 lists the 13 participants, who span viewer, creator, commenter, and moderator roles. Three (P10, P12, P13) were active moderators. Roles are participants’ own descriptions: several who called themselves viewers but also noted themselves posting comments and sharing content. Most are active on several Q&A platforms (i.e., Stack Overflow, Stack Exchange, Quora, Zhihu, CSDN), and five also take part in debate-oriented communities. Per our anonymity agreements, we report this coverage at the archetype level rather than naming specific subreddits or groups.

#### 3.3.2 *Procedure and Analysis.*

Five interviews were face-to-face and the rest by Zoom, Google Meet, or phone, in English, Mandarin, or Cantonese as each participant chose. All three moderator interviews were in English. To build rapport with interviewees, participants received the main questions at least two days in advance. The first author, an active OKC participant, led each interview, and at least one other team member attended. A semi-structured guide covered current participation, changes since generative AI, trust in AI-generated content, and adaptation strategies, and we added questions for each participant based on their pre-interview survey answers. Sessions lasted 20–70 minutes. In October 2026 we followed up with participants to confirm details, mainly on governance.

All sessions were audio-recorded, transcribed verbatim, and translated into English before analysis (about 11 hours). We followed thematic analysis [7]. After reading the transcripts and interview notes, two coders fluent in English, Mandarin, and Cantonese coded the data independently, line by line and over several passes, letting codes emerge in relation to the research questions. They then met to compare codes, resolved discrepancies through discussion, merged similar codes, and removed redundant ones, and we grouped the codes into themes through affinity diagramming [35]. We do not report inter-rater reliability, since reflexive thematic analysis treats coding as interpretive [8]. We judged saturation for the member themes yet we do not claim saturation for the three moderators, whose final two interviews (P12, P13) added governance themes. We report their findings as individual accounts and state where they agree and diverge (see Section 6.4). Quotes are lightly edited for grammar, with ellipses marking omitted text and square brackets marking added words, and pseudonymized.

### 3.4 Ethics and Positionality

*Ethics.* Community data were collected from public archives and analyzed only as monthly counts and samples of posts; no usernames were stored. Survey participants gave informed consent before seeing any items, and survey data are encrypted and accessible only to the research team. Interview participants were informed of their right to withdraw. Since moderator roles are public, moderators are potentially identifiable from role, tenure, and platform. P12 agreed to be identified as a UX.SE moderator. At the request of P10 and P13, we do not name the platforms or communities they moderate, refer to them as “the platform” or “the community,” and redact identifying details in their quotations. All quotations attributed to each moderator were shared with them for review and approved before submission.

*Positionality.* The first author has over eight years of active participation across OKCs (i.e., Zhihu, Reddit, Quora, Stack Overflow, Stack Exchange), and all authors use AI tools. This insider position gave familiarity with the practices under study. We limited its influence on the activity analysis by fixing the community list, inclusion criteria, and outcomes before collecting outcome data.

## 4 Findings 1: Where Asking and Answering Changed (RQ1)

We begin at the community level, comparing archetypes (Section 4.1) and the discussion each remaining question drew (Section 4.2), then look within archetypes (Section 4.3) and at members’ reports of their own behavior (Section 4.4).

### 4.1 Asking Declined by Archetype; Answering Did Not

Posting fell most in archetypes whose main activity a generative AI system can supply. Against their expected level, Content Generation communities had a median change of −45%, Topical Q&A communities −40%, and Social Support communities −32% (Table 3, Figure 2). By contrast, posting held in Learning and Perspective communities (+8%), where members come to argue with other people, and in Affiliation communities ($-2\%$), where they come for local news and advice. In Topical Q&A and Social Support communities the posts that fell are mostly questions and requests for help; in Content Generation communities they are shared stories, jokes, and photographs, so there the decline concerns shared content.

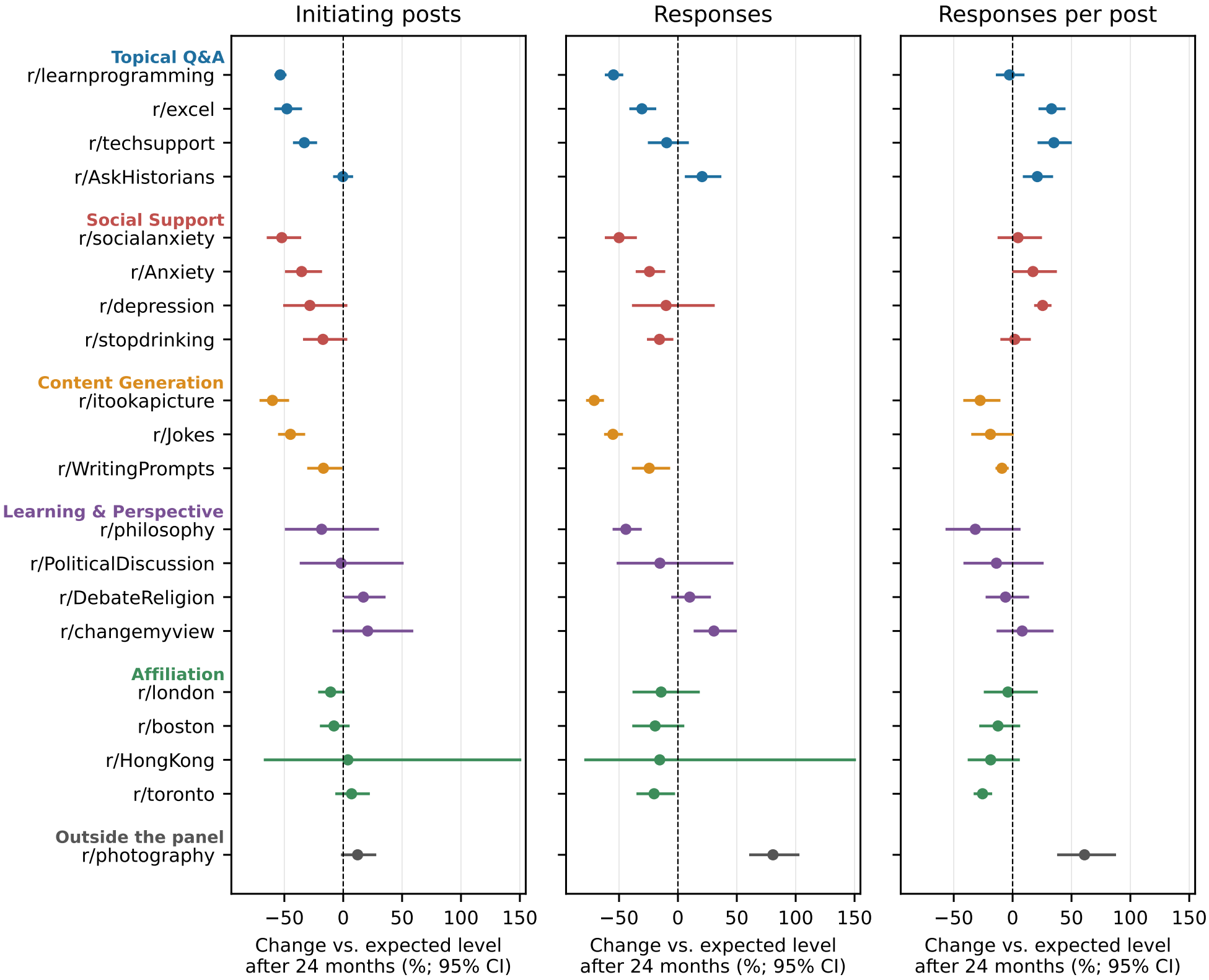

Fig. 2. Change against each community's expected level 24 months after December 2022 (percent; 95% CI). Model: log monthly counts, 2017–2025, pandemic indicator, month-of-year and protest indicators, Newey–West errors (see Section 3.1.4). Communities are grouped by archetype; r/photography lies outside the panel. Intervals are truncated at +150%. Monthly series for every community are in Appendix Figure 7.

Table 3. Change in activity by archetype, 24 months after December 2022, relative to each community's expected level (percent; 2017–2025 baseline with a pandemic indicator; Section 3.1.4). Median and range across the archetype's communities. The last row tests whether archetype groups the change (permutation test, 20,000 relabelings; about .22 of the variance is expected under random labels). Per-community estimates with confidence intervals are in Appendix Table 7.

| | | **Initiating posts** | | **Responses** | | **Responses per post** | |
|---|---|---|---|---|---|---|---|
| **Archetype** | $n$ | **Median** | **Range** | **Median** | **Range** | **Median** | **Range** |
| Topical Q&A | 4 | −40 | −53 to 0 | −20 | −55 to +21 | +27 | −3 to +35 |
| Social Support | 4 | −32 | −52 to −17 | −20 | −50 to −10 | +11 | +2 to +25 |
| Content Generation | 3 | −45 | −60 to −17 | −55 | −71 to −24 | −19 | −28 to −9 |
| Learning & Perspective | 4 | +8 | −18 to +21 | −3 | −44 to +31 | −10 | −32 to +8 |
| Affiliation | 4 | −2 | −11 to +7 | −17 | −20 to −14 | −16 | −26 to −4 |
| Archetype test | | $\eta^2 = 0.55, p = .02$ | | $\eta^2 = 0.36, p = .15$ | | $\eta^2 = 0.64, p = .005$ | |

The formal test confirms this grouping. Archetype explained 55% of the between-community variance in posting ($p = .02$), against 22% expected from random labels, and the result held without r/HongKong, with pandemic months excluded, with 12-lag errors, with a November 2022 break, and with a window ending in October 2024 (all $p \leq .04$; Appendix Table 8). Topical Q&A communities did not decline more than the other archetypes combined ($p = .12$), because Content Generation and Social Support communities declined as much.

Comments, in contrast, did not follow archetype lines. They fell in most communities, but archetype explained no more of their variation than random labels ($\eta^2 = .36$, $p = .15$; $p$ between .08 and .19 across specifications). Members stopped starting conversations in some kinds of communities, whereas the decline in replies did not depend on the kind of community.

## 4.2 Fewer Questions, More Discussion in Q&A Communities

Where posting fell in Q&A and support communities, each remaining post drew more replies. Comments per post rose against the expected level in three of the four Topical Q&A communities (r/techsupport +35%, r/excel +33%, r/AskHistorians +21%) and in two Social Support communities (r/depression +25%, r/Anxiety +17%). Archetype explained 64% of the variance in this measure ($p = .005$), and Topical Q&A communities gained more than the other archetypes ($p = .006$). Content Generation communities, by comparison, lost both posts and comments per post (median $-19\%$). P2 described which questions still reach the community: *“If it’s a syntax error or a standard textbook concept, I go straight to DeepSeek or ChatGPT. I only bring it to the forum when there’s no consensus or when I need someone who has actually deployed it in production.”*

The rise is specific to these communities and is not a mechanical result of losing posts. Comments per post fell in the eight general-interest reference subreddits (median $-15\%$), as they did in Affiliation ($-16\%$) and Learning ($-10\%$) communities. Across the 19 communities, a community’s change in posts did not predict its change in comments per post (Spearman’s $\rho = -.13$, $p = .59$): Content Generation communities lost as many posts as Topical Q&A communities (median $-45\%$ and $-40\%$) but also lost comments per post ($-19\%$). Holding post change constant, Topical Q&A communities gained 33% more comments per post than the other communities (permutation $p = .006$; Supplementary S7). The pattern matches Quinn and Gutt’s finding that the questions remaining on Stack Overflow became more complex [49]. Post length, however, does not show it: between 2021 and 2025, post bodies became slightly longer in most communities (median +6 words), but the change was unrelated to how much a community’s posting declined (Supplementary S6). We did not measure question difficulty directly.

## 4.3 Within an Archetype, Communities Diverged

Communities of the same archetype nevertheless diverged, along the kind of question each serves. Among Topical Q&A communities, r/learnprogramming lost 53% of its expected posts and r/excel 48%; both center on novice coding and formula questions, the kind for which Stack Overflow questions also fell [11, 16]. r/techsupport, which diagnoses problems on one person’s machine, lost 33%, and r/AskHistorians, whose rules require in-depth, sourced answers, lost none. Among Social Support communities, r/socialanxiety lost 52% and r/stopdrinking, where members motivate one another to stop drinking, 17% (an interval including zero). Content Generation shows the same spread: image and joke posting fell by 60% and 45%, and story writing on r/WritingPrompts, which bans AI responses, by 17%.

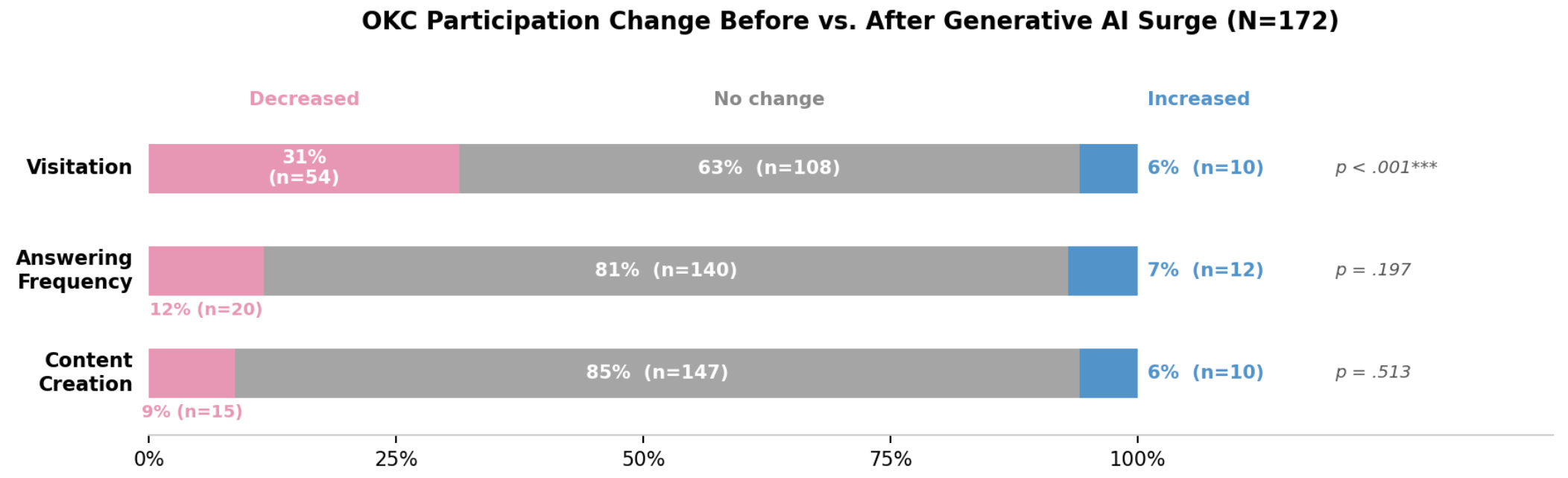

Fig. 3. Self-reported frequency of visiting, answering, and content creation before and after widespread generative AI availability ($N = 172$; five-point frequency scale).

Two traits measured in 2021 also separate communities that declined from those that held. Communities whose post titles were more often written in the first person, that is, personal requests and disclosures, lost more posts (Spearman's $\rho = -.73$, $p = .001$), also within archetypes ($\rho = -.53$, $p = .02$), and an independent 2021 sample replicated the association (Supplementary S6). Communities whose posts drew more replies in 2021 held their posting ($\rho = +.68$, $p = .002$), although within archetypes this association was weaker ($\rho = +.35$, $p = .14$). Larger communities lost more posts across archetypes but not within them, and age, subscriber count, the share of question titles, and rules on AI content were not associated with the change (Supplementary S5). We examined these traits after the main analysis, so they are leads for future tests.

## 4.4 Members Report Asking Less and Answering as Before

Survey respondents, mostly students and researchers who use Q&A platforms, described the same change in their own behavior. Visitation declined (mean $\Delta = -0.40$, Wilcoxon $W = 322.5$, $p < .001$, $r_{\text{rb}} = .690$): 31% visited their primary community less often and 5.8% more often. Answering did not change (mean $\Delta = -0.07$, $W = 197.5$, $p = .197$; 81.4% unchanged), nor did content creation (mean $\Delta = -0.02$, $W = 139.0$, $p = .513$; 85.5% unchanged) (Figure 3). Asked how AI had affected their participation, 47% reported a decreased need to ask questions, and 66% had used AI at least occasionally instead of asking a question in a community. P10, a moderator with 12 years of platform experience, summarized the pattern: *"AI makes finding things faster but makes communities quieter."*

In sum, asking declined more than answering across communities and members. Posting fell in archetypes whose main activity AI can supply, while the questions that remained in Q&A communities drew more discussion and survey respondents answered as often as before.

# 5 Findings 2: Where Members Draw the Line (RQ2)

Turning from communities to members, this section asks how members decide which questions to take to AI and which to bring to people: where they draw the line (Section 5.1), the trust gap behind it (Section 5.2), and how the line varies with role (Section 5.3) and AI use (Section 5.4).

## 5.1 Routine Questions Go to AI; Questions That Need People Stay

Members now consult AI first and bring to the community the questions whose answers someone must stand behind. Over half of survey respondents (55%) consult AI often, very frequently, or always before deciding whether to post, and when they have a problem, 39% turn to AI tools, 19% to Q&A platforms, and 42% decide case by case. Interviewees described what remains for the community: P1 used AI for “a quick starting point” and the community “only when the correctness really matters,” and P7 drew the boundary this way: *“I use AI first when I need a rough map, but I ask people when I want to know if it actually works.”*

Moderators located the line in the kind of question. P12, a UX.SE moderator who took part in an answer-bot trial on the site, reported that for basic questions moderators “really couldn’t tell” bot answers from human ones, whereas for complex questions “sometimes you can tell”; for “let’s say 80% of the questions,” asked by people “in that junior to mid level,” he did not think moderators could tell. P13 described the impact of AI as “highly context-dependent”: questions in his community “require a level of mathematical precision and current literature knowledge that LLMs simply cannot reliably provide.”

Other interviewees drew the line in the same place. P2 asks AI first when a question is “technical, factual, or something I feel embarrassed to ask,” and P9 takes “simple and private questions to AI because it is immediate and I do not have to wait for replies,” but still posts “when the question needs local knowledge, personal experience, or a discussion where several people can compare different answers.” P4 summarized the difference: *“AI can give me an answer, but the community can tell me whether that answer works in real life.”* P6 valued the community’s willingness to disagree: *“Humans usually criticize more than AI, unless you intentionally ask it to challenge you, but usually it’s sycophancy.”*

In Reddit support and local communities, interviewees placed the line at lived experience and local context. P5 said: *“In the local and peer-support communities I follow, people come for lived experience and local reality checks. AI can provide a quick answer, but it often misses the cultural and local context.”* P7 said that in support communities “people still value answers from members who have actually faced similar situations,” and recalled a friend who asked a support subreddit for help with a family matter, received a reply that read as AI-generated, and never returned. P10, a moderator, added that in these communities “a confident but generic AI answer can be misleading.”

Survey respondents drew the same line in their open-ended answers. S53 suggested that *“it depends on the topic of the Q&A communities, communities related to relationship maybe harder to be replaced by AI”* and proposed *“shifting the focus of the communities to something that AI cannot generate.”* S169, writing in Chinese, distinguished subjective questions and personal sharing from questions with a standard answer *“like 1+1=2”* and listed what AI cannot answer: *“fixing a problem not in its database, highly specialized knowledge, or future events.”*

## 5.2 A Trust Gap Between Personal Use and Community Content

Respondents trusted AI more as a personal tool than as a source of community content. Within participants, trust in AI-generated answers in general ($M = 4.25$, $SD = 1.48$) exceeded trust in AI-generated content in Q&A communities ($M = 3.27$, $SD = 1.58$; Wilcoxon $W = 644$, $p < .001$, $r_{\mathrm{rb}} = .82$); 61% rated general trust higher and 9% lower. The gap was present among both daily (mean difference 1.24 points) and non-daily users (0.63; both $p < .001$). As the general item asked about trust and the community item asked for agreement, part of the gap may reflect the different response formats. The 12-item trust scale in general AI reveals habitual use without broader trust. Familiarity was the single highest-rated item ($M = 5.02$), yet perceived integrity of AI was the lowest item across the entire battery ($M = 3.16$), and overall trust was similarly subdued ($M = 3.73$). Suspicion ($M = 4.35$) and wariness ($M = 4.24$) both exceeded the midpoint.

The other attitude items point the same way (see Figure 4; instrument in Appendix C). Respondents rated active communities as important ($M = 5.38$) and agreed that AI reduces original human content ($M = 5.21$), while the quality of AI content and its enrichment of the community fell below the midpoint.

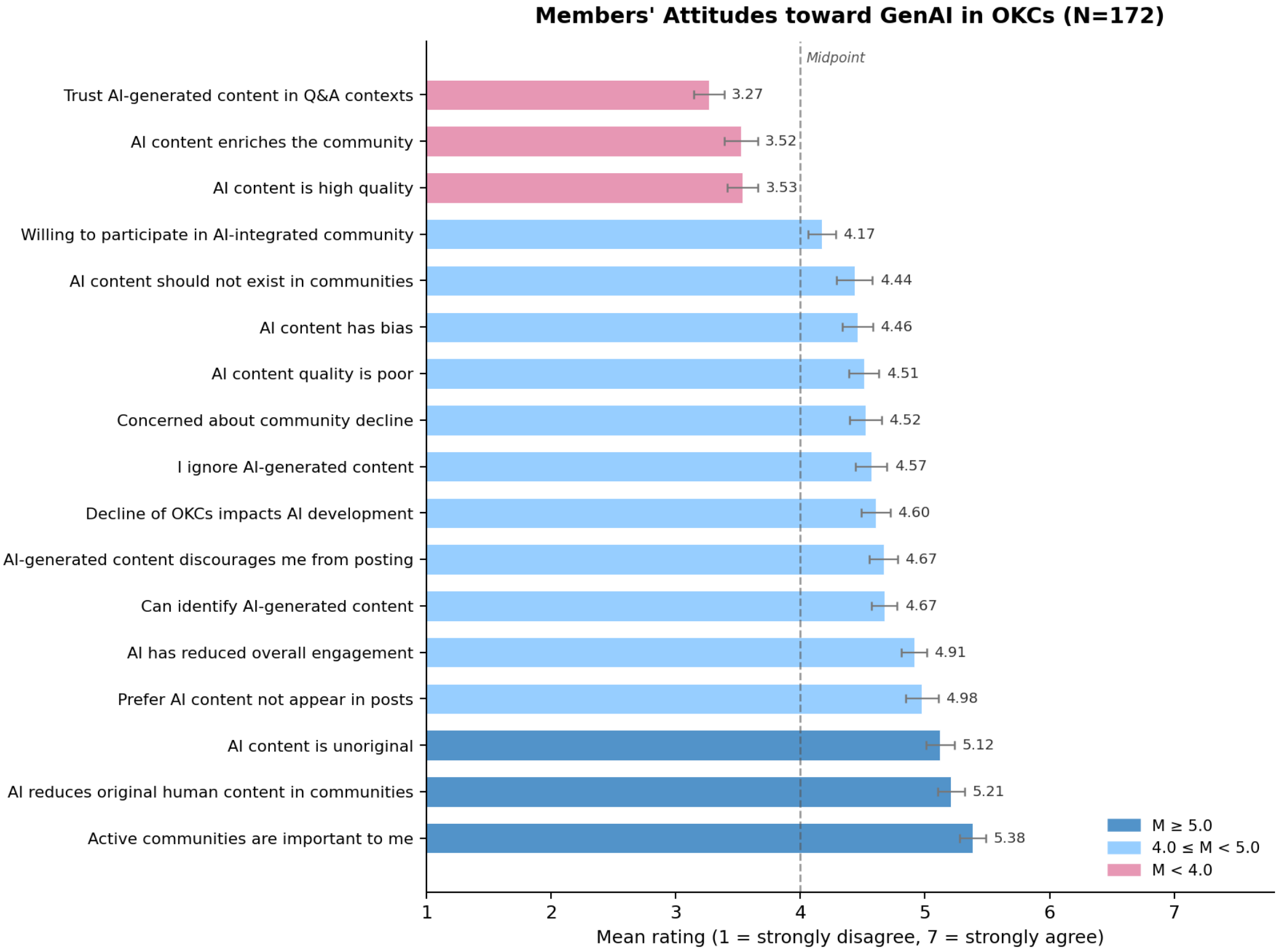

Fig. 4. Mean ratings on attitude items about generative AI in community content and engagement ($N = 172$; 1–7 scale; error bars = $\pm 1$ SD), sorted by mean.

Interviewees explained the gap by what a community answer carries and an AI answer lacks. P5, a creator who uses AI regularly, said: *“AI’s answers sound confident… but without examples, I don’t believe them. OKC posts come with reputations, votes, and back-and-forth.”* P2 named verifiability (*“I can’t verify who said it”*), and P8 had stopped contributing because *“I can’t always tell if an answer is from AI or a real person.”*

## 5.3 Responses by Self-Reported Role

Where members drew the line varied by their community role. We categorize interviewees by their self-reported positions as creators, viewers, and moderators, corresponding to stages in Preece and Shneiderman’s reader-to-leader framework [47]. Below, we present the recurring patterns across each self-reported role in our qualitative data.

***Creators:*** *reputation and guarded use.* All three self-reported content creators (P3, P5, P11) expressed strong skepticism toward AI contributions. P3 linked this skepticism to reputation earned through sustained effort: *“My gold badge came from curating one canonical answer over months, not quick hits”*; AI-generated posts that mimic polished answers without comparable labor devalue reputation signals. Creators restricted AI to private drafting while reserving evaluative judgment for the community, and as AI-generated content proliferated, P3 migrated toward smaller specialist spaces that *“still feel human.”* P11, who avoids AI tools entirely, dismissed AI-generated posts as *“making up stories… not creating.”*

***Viewers:*** *efficiency.* Most of the participants who primarily browse (P2, P4, P8, P9) were noticeably more accepting. P4, unable to distinguish AI from human answers, reasoned: *“As I can’t tell the difference, why might I not as well stick with AI for direct answers?… What is my point to choose?”* This aligns with Quinn and Gutt’s finding that casual users migrated to AI most readily [49].

Several viewers also began answering questions with AI assistance. P1 consults AI for suggestions and verifies outputs before posting, recalling, *“(AI) does make me answer more and more actively now. That never happened before.”* Similarly, P4 turns to AI *“when I do not know how to begin answering a question,”* using its output *“as a starting point for my answer,”* while P2 builds upon AI explanations despite noting that *“sometimes the answer feels too general and homogeneous.”* P9 reflected on the epistemic cost of this shift, saying, *“Using AI makes me feel as if I can answer almost anything. In the past, the important thing in OKC was being able to ask questions and openly say, ‘I don’t know’… Now we can ask AI privately and return with an answer, which can make us appear to know everything. I sometimes feel that I am losing that honest spirit of learning from others.”* Notably, self-identified content consumers in the survey did not report answering more frequently (2% answered more and 8% less), indicating that AI-assisted answering emerged specifically in our interviews rather than in survey self-reports.

***Moderators:*** *uncertain provenance.* The three moderators (P10, P12, P13) were neither blanket opponents nor uncritical adopters of AI. P10 highlighted the growing ambiguity of content provenance: *“Frankly speaking, my friends and I can’t promise the content we moderate is from human or AI users. Among us, we called this an actual Rashomon.”*[3] We examine their governance practices in Section 6.4.

## 5.4 Differences by AI-Use Frequency

Daily AI users were more accepting of AI in communities than non-daily users. After Holm correction, they were more willing to join AI-integrated communities and less likely to see AI content as unoriginal, to prefer that AI not appear in their posts, or to report that AI content discourages their posting ($r_{\mathrm{rb}} = .24–.28$; Figure 5). Notwithstanding, the two groups agreed that AI has reduced community engagement ($M = 4.93$ vs. $4.89$). These comparisons portray groups defined by self-reported use and do not show that AI use changes attitudes.

It is reasonable to conclude that members take routine questions to AI and bring to people the questions whose answers they need to verify, fit to their situation, or trust because someone stands behind them. Creators and non-daily AI users drew this line more tightly than viewers and daily users.

# 6 Findings 3: How Communities Respond (RQ3)

Finally, we turn to how members and moderators are responding by the strategies (Section 6.1) and proposals (Section 6.2) that survey respondents favored, members’ own adaptations (Section 6.3), and moderators’ perspectives on governance (Section 6.4).

## 6.1 Preferred Sustainability Strategies

The most endorsed strategies were improving moderation (59%) and fostering niche or specialized communities (53%); integrating AI tools into community interaction drew 38%, and six write-in responses (3.5%) proposed banning AI content (Figure 6). Respondents thus favored moderation and specialization over AI integration, although more than a third also endorsed integration.

[3] In Akira Kurosawa’s film *Rashomon* (1950), witnesses give incompatible accounts of the same event.

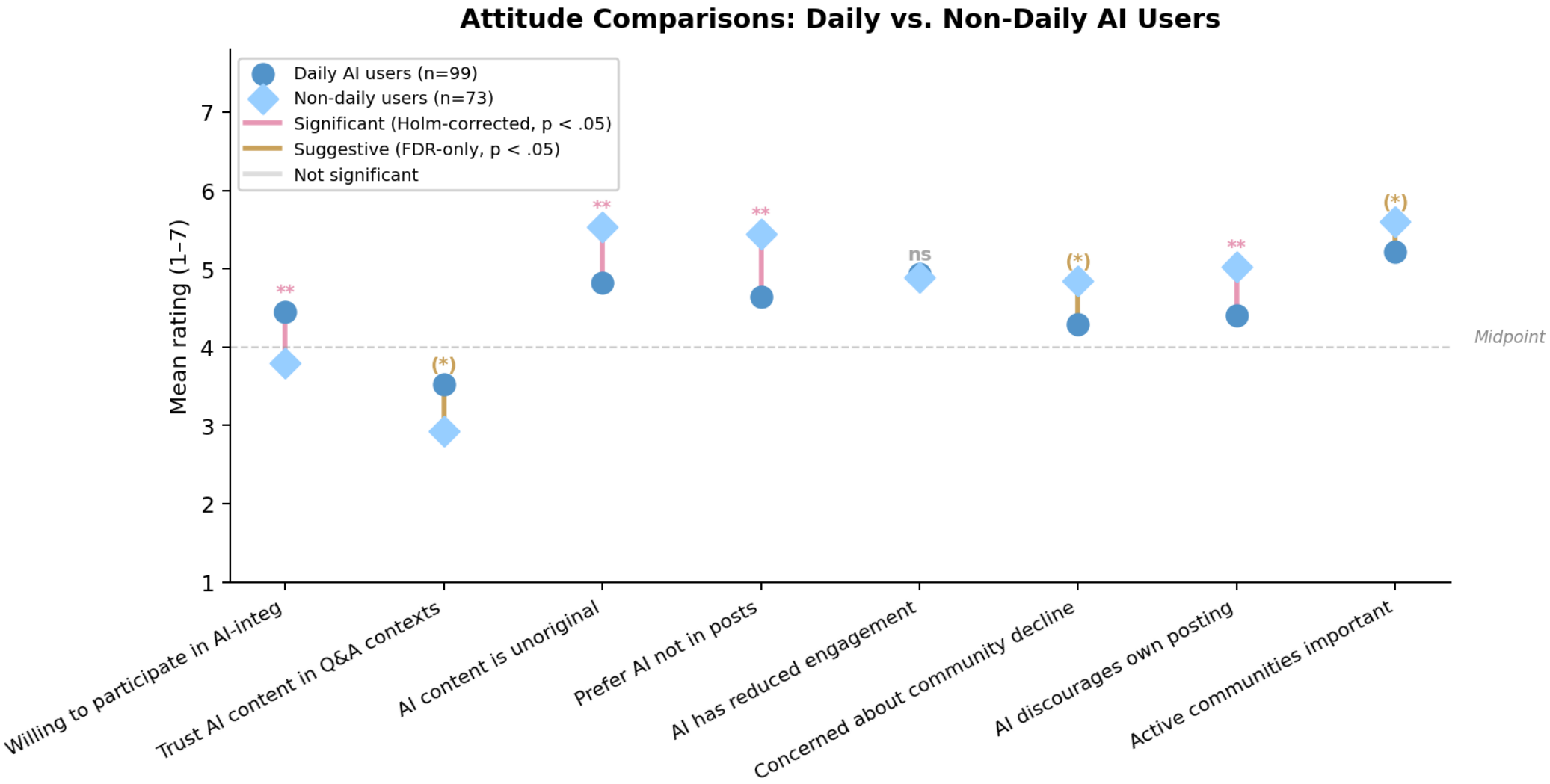

Fig. 5. Daily ($n = 99$) and non-daily ($n = 73$) AI users on eight attitude items, with rank-biserial correlations; corrected $p$-values are in Appendix Table 11.

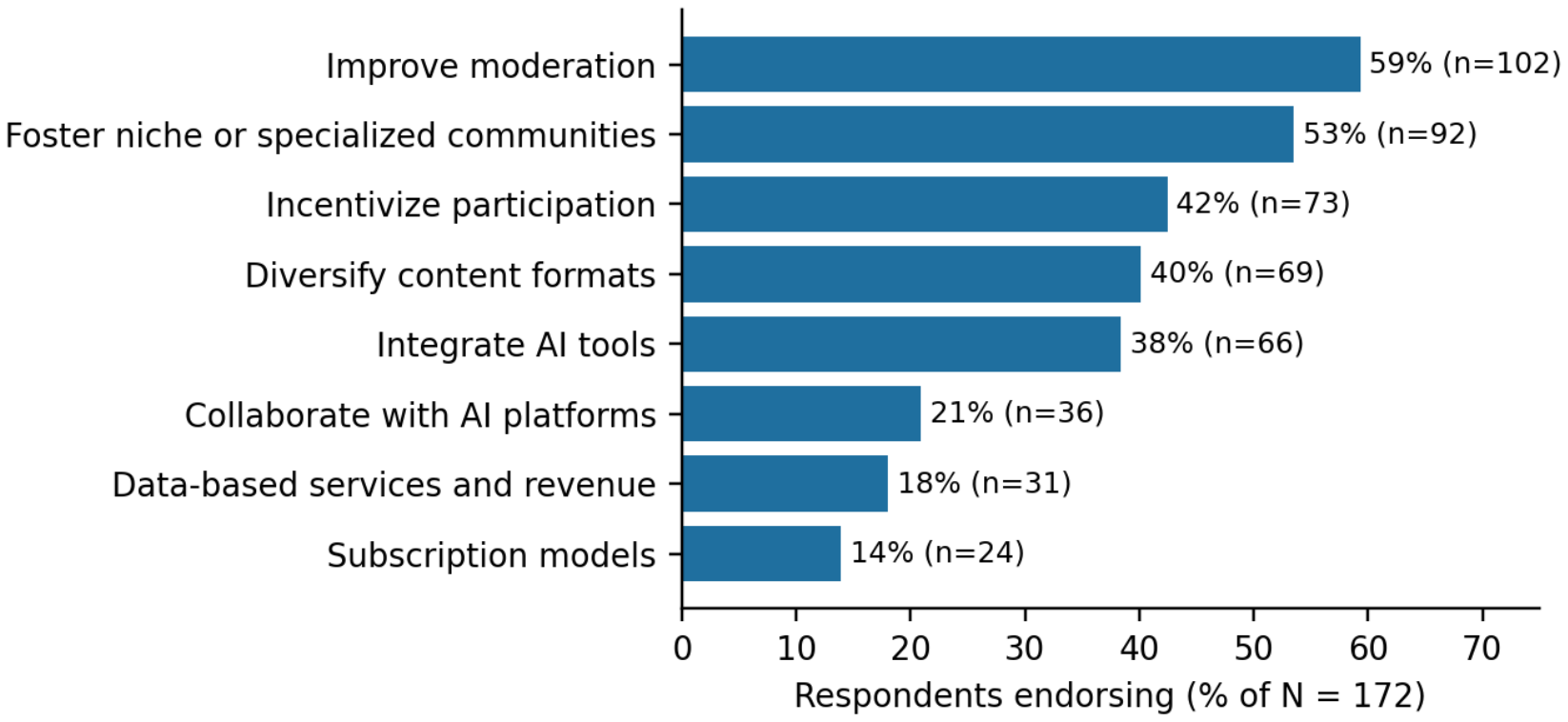

Fig. 6. Endorsed sustainability strategies reported in our survey (multi-select; percentages sum to more than 100%). Chinese- and English-language responses and spelling variants of the same option are merged.

The preference for niche communities fits the observation that people spread their participation across overlapping communities that serve different needs [61]. P12 described why specialization matters and how little support it receives: *“As long as people keep asking the harder questions, then yeah, I think we’re always going to be ahead of what the AI can do. But we’re not pushing for that in any meaningful way.”*[4]

[4] In 2023 the UX.SE community discussed raising the bar on question quality as a response to AI-generated content [64].

## 6.2 Open-Ended Proposals

Forty of the 172 respondents answered at least one of the two optional open-ended questions, on the role of moderators and on further ideas for sustaining communities (see Supplementary Table S2 where respondents are labeled S1–S172). The most frequent codes were community rules that limit, separate, or exclude AI content ($n = 11$), human or social interaction as what the community offers ($n = 10$), and labeling or detecting AI-generated content ($n = 8$).

Three respondents proposed that communities decide where AI may appear: an AI-free version of the community (S144), separate communities with and without AI (S19), or AI limited to polishing text, with *“a public AI Q&A section where everyone can comment on and challenge the AI”* (S154). Two proposed recognizing helpful contributions (S26, S74), and two proposed money or commerce (S47, S73). Two respondents raised costs: S103 warned that *“anything written in formal English is automatically assumed to be AI-generated,”*, echoing documented risks of stylistic misattribution [24], and S89 described more work for answerers, as people arrive with an AI suggestion that *“broke everything”* and ask what it got wrong. Note that these counts indicate which ideas occurred to respondents and do not estimate how common they are.

## 6.3 User-Driven Adaptations

*Disclosure and provenance.* The most common demand was to know whether content is AI-generated and who is responsible for it. P2 said, *“Flagging AI-generated content should be mandatory… if a post comes from a bot, label it and require sources,”* and P5 relied on a temporal signal: *“I trust posts with ‘last updated’ notes; if AI answers lack that, I skip them.”*

*Recognition for maintenance.* Several participants proposed rewarding maintenance over speed: *“Give badges for thorough sourcing or for improving old posts”* (P5); *“If I add references and raise an answer’s trust score, that should count more”* (P4). P12 described a decade of moderation that yields no return outside the community (*“Am I financially rewarded for (it)? No… Does that help me get a job? No.”*) and noted that forum contributions cannot serve *“as social proof of your knowledge, experience and output”* the way a GitHub profile does. This underscores how volunteer maintenance strains traditional mechanisms of generalized reciprocity [32, 69] when the current community reputation remains non-portable across platforms.

*Selective engagement and bridging.* P4, facing tags flooded with AI spam, withdrew (*“I’d rather not engage than police threads”*). Others (P1, P5, P10) proposed an AI agent that posts a user’s question and its labeled AI answer back to the community for review, so that AI-assisted answers enter the community archive. P10 supported this (*“Let’s face it, AI is not bad”*) while enforcing his own sub-community’s ban on AI-generated content.

*A say over platform AI features.* Members wanted to decide whether platform AI features appear in their communities. P3 asked for “a clear option to turn them off” when platforms place AI summaries above a discussion and said that communities “should be able to vote on whether they want AI features in their spaces.” P11 added that “moderators should have the authority to disable them when they harm the quality of discussion,” and P1 warned that “if users cannot disable these features, they lose control over how they encounter community knowledge.” P8, who does not use AI tools, wanted to switch them off “completely,” and even P9, a heavy AI user, held that users should choose because “we are the ones affected.”

## 6.4 Moderator Accounts of Governance

The three moderators gave individual accounts from different communities. They agreed that generative AI had changed moderation work but differed on most specifics. On detection, P10 and P12 found AI-generated content hard to tell from human content, whereas P13’s members recognized it quickly. On AI itself, P13 excludes it, P10 welcomed AI-assisted workflows while enforcing his community’s ban, and P12 joined the UX.SE answer-bot trial to shape it. Crucially, two (P10, P12) highlighted their little influence over platform decisions.

***New moderation work.*** P13, who moderates a specialist technical community, described a new kind of work:

> *“Ever since ChatGPT got popularized, we fairly often get visitors who mistake our website for being a ChatGPT-like service itself… Cleaning that up has become a bizarre and completely new moderation chore.”*

He added that this noise risks driving away experts who tire of policing it. His members, many of them researchers in the field, recognize hallucinated mathematical content and downvote it “into oblivion almost instantly”; we do not generalize this to communities without such expertise. His community’s AI rule was set for the whole platform (“we followed the broader [platform’s] lead”), and he proposed *“a partnership”*: the platform should build automated filters for low-effort prompt spam, while judging answer quality on a niche topic “will always require volunteer moderators and subject-matter experts.”

***Platform trials and limited influence.*** P12 joined the UX.SE answer-bot trial[5] to “understand and guide the company’s technological implementation” before it arrived. The community had no part in deciding what the trial tested: *“the questions that they used in the trial didn’t cover the range of questions that I might expect for our community. But I didn’t design the trial.”* He documented the bot’s limits and raised concerns through the available channels, and described the response: *“I have been given these chances to speak with them, but they’ve not really responded in any way… there are higher priorities in terms of what the business prioritizes.”* P10 described the same distance: *“New AI tools are often rolled out without consulting the moderators who have to deal with the consequences… By the time we know about it, the feature is already live, and we are left to handle the confusion, misuse, and additional workload it creates,”* work that moderators do as volunteers because “we love the community.” P11, a long-serving creator, described the relationship from the contributor side: *“It feels like the platform profits while we do the hard work… I feel being betrayed and am like hidden labor without salary”* [60]. These accounts match Wu et al.’s study of the 2023 Stack Exchange strike, in which contributors described a platform that disregarded their role in governance [70].

Contributors and a moderator raised the same concern about AI training. P3 said: *“We spent years contributing careful, well-researched answers for free. It is frustrating to think that platforms can package this knowledge, profit from it, or license it for AI training without informing contributors or sharing any of the value with them.”* P8 noted that people “contributed because they wanted to help the community” and had not agreed to their work being used to build products that platforms monetize, and P13 asked that contributors have “more transparency and some meaningful choice about whether their posts are used for AI training.”

All in all, members and moderators respond by protecting the questions that need people: keeping AI content identifiable, specializing, rewarding those who maintain knowledge, and seeking a say over platform AI, work that falls largely on volunteer moderators.

## 7 Discussion

To answer what human knowledge work remains in online knowledge communities once generative AI can supply routine answers, our three studies converge on the conclusion that asking has become the scarce contribution. Posting fell where AI can supply the main activity, and the questions that remained in Q&A communities drew more discussion (RQ1); members reserve for human peers the questions that demand verification, context, or accountability (RQ2); and members and moderators protect those questions despite having little say over the platform features that shape them (RQ3). Here, we examine what shifts to AI versus what remains human (Section 7.1), provenance (Section 7.2), and community–platform relations (Section 7.3). Building on these insights, we introduce the ADAPT framework (Section 7.4) and conclude with future directions (Section 7.5).

[5] Documented in the site’s public record: https://ux.meta.stackexchange.com/questions/3484/

## 7.1 What Moves to AI and What Stays

Our results support part of the archetype prediction (Section 2.2) while revising the rest. Archetype predicted where asking declined: posting fell where AI can supply the primary activity, such as an answer, a joke, an image, and held steady where members gather to debate or connect with others. However, archetype did not predict where answering declined and left substantial variation unexplained. Prinster et al. introduced archetypes as a vocabulary for selecting and comparing communities [48]. Our findings suggest that this taxonomy serves as a useful first guide to where asking shifts to AI, though not as a deterministic forecast for any single community.

Within archetypes, variation followed the specific types of questions a community serves. Task-based models of automation hold that occupations sharing the same title are affected differently depending on the tasks they bundle [4], and online communities bundle questions in much the same way. Novice coding and formula queries have standardized answers that a chatbot can resolve in a single exchange, and communities centered on them lost roughly half of their expected posts. By contrast, sourced historical analyses and hardware-specific troubleshooting require evidence or localized context, and those communities experienced far smaller declines. Members drew the exact same boundary in our survey and interviews (see Section 5.1). Communities oriented around personal requests also lost more posts overall, yet within them the share of personal requests did not fall (Supplementary S6), indicating a broad reduction across all post types.

In light of these results, asking, rather than answering, has emerged as the scarce contribution. What declined along archetype lines was the supply of initiating posts, namely questions and help requests in Q&A and support communities, whereas each remaining question attracted more replies. P12 articulated this dynamic within his own community before we observed it in our behavioral data: *“I think asking questions for a senior person is more important than answering them… not a lot of seniors are good at asking hard questions.”* This shift carries direct implications for how online knowledge communities sustain themselves. Members answer strangers to offer help and build reputation [34, 69], motives that require open questions to act upon. A community that retains its answerers while losing its askers preserves the capacity to respond, yet loses the catalyst that prompts response.

Other interviewees identified compelling questions as the primary reason they still visit communities. P6 noted that *“questions are important; some interesting ones can make me stay and leave a comment there,”* making it *“precious to still have a corner online that is so fresh.”* Similarly, P9 distinguished routine AI answers from *“the kind of interesting question (a person) can ask… that’s a different level.”* Well-crafted questions are what members find hardest to replace, and precisely what communities now receive in shorter supply.

Our interviews also point to an underlying social mechanism driving this scarcity. Asking a question begins with an explicit admission of *“I don’t know,”* an act that carries social risk [19] and on which Q&A communities rely [1]. Viewers who now consult AI privately before posting its answer to the community described losing that stance; as P9 observed, they can now *“appear to know everything”*. This practice simultaneously suppresses new questions while injecting AI-generated answers via members who would previously have remained readers, introducing the very content that community rules and member trust boundaries are designed to filter out.

As these mechanisms are inferred from community-level patterns rather than direct content-level measurement, alternative explanations such as topic-specific shocks and community life-cycle stage [62] remain possible for individual communities. Appendix F formalizes our three interpretive mechanisms (task substitutability, harder remaining questions, and human interaction seeking) as falsifiable conjectures with concrete tests for future work.

Overall, our findings point to a structural shift in how collaborative knowledge work is organized: generative AI decouples private help-seeking from public community participation. In traditional online communities, resolving routine uncertainty required asking in public, which simultaneously onboarded newcomers [47] and supplied the open problems that motivated veteran answerers [34, 69]. When chatbots absorb routine queries privately, communities experience a hollowing-out of low-stakes, entry-level interactions while concentrating human effort on complex, context-dependent deliberation. For CSCW research, this means declining post volume should not be read simply as community abandonment, and evaluating community vitality requires pairing volume metrics with measures of conversational depth such as replies per post benchmarked against platform-wide baselines. Moreover, sociotechnical designs for the AI era must go beyond moderating AI outputs to actively scaffold human question-asking and lower the social cost of openly admitting *“I don’t know”* [19].

## 7.2 The Trust Gap and Provenance

Alongside these shifts in participation, our survey reveals a context-dependent trust gap: respondents trusted AI substantially more as a personal assistant than as a source of content inside Q&A communities, even while reporting low perceived AI integrity and high suspicion. In private use, individuals can verify outputs themselves, whereas unattributed AI answers posted into public forums lack both personal oversight and the reputation, peer voting, and accountability that make human contributions credible. Platform responses to this problem have largely centered on detection and removal, yet detection performs unevenly, as moderators’ divergent perspectives illustrate. Human heuristics for identifying AI-generated text are unreliable [28], and moderators enforcing AI policies often fall back on labor-intensive heuristics [37], although classifiers trained on specific models may offer targeted utility when a community knows which tools its members use.

Our findings reveal a complementary governance strategy that directly addresses this context gap by making the provenance of contributions explicit. P2 called for mandatory disclosures and citations, P5 relied on “last updated” markers, and P4 advocated crediting members who supply references, aligning with reputation systems that render the effort and quality of contributions legible [52]. Correspondingly, surfacing community posts and social cues alongside chatbot responses increased learners’ trust in Wang et al.’s study [66], indicating that the social markers conferring credibility in online communities can transfer into AI interfaces. Yet provenance mechanisms carry distinct operational and social costs. Labels relying on moderator judgment compound moderation workloads; labels relying on self-disclosure or edit histories shift verification burdens onto posters and platforms; and aggressive labeling risks falsely accusing human authors.

## 7.3 Consulted but Unable to Refuse

Protecting the questions that require human judgment also depends on whether communities can shape the AI features introduced on their platforms. Tension between volunteer communities and commercial platforms is well documented, spanning the Reddit blackout [39], the civic labor of moderation [40], and the 2023 Stack Exchange strike [51, 70]. Our findings extend this literature to platform-initiated AI trials, where a moderator joined an official pilot to help steer its design and documented its limitations, only to receive no response. Public records from Stack Exchange reflect the same dynamic. In February 2025, staff opened a discussion asking which parts of the network could be “cut away”; the top-voted response urged the company to remove large language model (LLM) text-generation features, describing “a rift between you (the company) and the community” that “grows bigger” with every LLM experiment [58]. A subsequent commenter characterized this impasse as a *values dissonance* between a company treating “integrating LLMs into the site” as its goal and a community viewing integration itself as the problem, prompting the staff facilitator to ask: *“is ‘no’ an option?”* Across these cases, communities were invited to offer feedback yet lacked the authority to refuse.

These dynamics also complicate classic public-good models of online knowledge communities, which assume that contributors share in setting collective norms and rules. Ostrom’s design principles for enduring commons similarly stipulate that individuals affected by operational rules must be able to participate in modifying them [44]. On commercial platforms, however, the community that generates value and the corporation that governs the infrastructure are distinct actors with diverging interests, a separation that generative AI brings into sharp relief. Member contributions become training data without explicit consent, AI tools launch before moderators are informed, and platform trials proceed without incorporating moderator feedback. Essentially, contributors and moderators sustain the underlying knowledge base while holding little say over how platform-level AI features use or reshape it.

## 7.4 ADAPT: A Provisional Design Framework

To translate our empirical findings into actionable guidance, we propose ADAPT, a provisional design framework that adapts knowledge commons governance [21, 44] to platforms whose AI features draw on community knowledge. Rather than treating AI integration as a uniform technical upgrade, each principle interrogates three questions: *who sets the rules*, *who performs verification and maintenance labor*, and *who captures the resulting value*. Drawing on triangulated evidence across our behavioral data, survey, interviews, and public platform records (see Table 9 in appendix), we outline five concrete sociotechnical shifts for sustaining human-centered communities.

*A: Anchoring governance in community tasks.* Platform-wide AI policies fail as they overlook how differently communities bundle knowledge tasks. Ostrom demonstrated that enduring commons match rules to local conditions [44], and online communities already tailor content norms to domain practices [18]. Anchoring governance in community tasks means calibrating AI boundaries around the epistemic nature of the questions members bring, while actively protecting the human act of asking. A beginner programming forum dominated by routine syntax queries may welcome AI-assisted drafts for standard troubleshooting, whereas a historical or clinical community built on verified sources may restrict generative text while permitting AI solely for search or citation formatting. Across both settings, governance must preserve low-stakes spaces for novices to ask basic questions publicly rather than pushing all entry-level curiosity into private chatbots. Key open questions for implementation include how to measure task-level substitutability in practice and how differentiated local rules affect cross-community participation.

*D: Designing provenance beyond detection.* Relying solely on post-hoc AI detection locks moderators into an unsustainable arms race and risks falsely penalizing human authors (Section 7.2). Instead, platforms should treat provenance as core infrastructure, recording authorship, source citations, revision histories, and degrees of AI assistance. Extending reputation systems that make the effort behind a contribution legible [52], provenance bridges the context-dependent trust gap by restoring the accountability cues missing from unattributed AI text [66]. Crucially, provenance requires a balanced division of labor. For example, *platforms* provide low-friction disclosure interfaces, *contributors* declare AI assistance, and *experts* judge epistemic quality. Designing such systems must carefully navigate contributor privacy, labeling workload, and the risk of false accusations.

*A: Aligning economic interests.* Generative AI alters the political economy of online knowledge communities by turning volunteer contributions into commercial training corpora and licensed datasets [17], intensifying what Terranova termed free labor [63]. When community archives generate external licensing revenue while contributors receive neither compensation nor portable credit, generalized reciprocity erodes. Aligning economic interests requires building tangible return pathways. Individually, platforms can support portable professional credentialing that links verified curation and high-impact answers to career portfolios. Collectively, where post-level attribution in model training is intractable, platforms can adopt collective licensing models inspired by music performance-rights organizations to channel a share of blanket AI revenue back into community infrastructure and moderator stipends, while carefully evaluating how financial incentives interact with intrinsic volunteer motivation.

*P: Pivoting incentives toward stewardship.* Whereas economic alignment addresses external value capture, pivoting incentives reshapes internal recognition. Platform reputation systems and badges powerfully steer member effort [2]. When fluent text can be generated effortlessly, rewarding raw posting volume incentivizes low-effort AI output while undervaluing the human labor that keeps a knowledge base reliable. Asking has become the scarce contribution in the generative AI era. Communities should therefore recalibrate reputation metrics toward stewardship and problem formulation, such as rewarding source verification, updating outdated threads, mentoring newcomers, alongside explicitly recognizing incisive, well-contextualized questions and lowering the social risk of publicly saying *“I don’t know”* [19]. Future deployments will need to test whether stewardship and question-focused recognition improve long-term contributor retention without inviting metric gaming.

*T: Transcending AI ecosystem lock-in.* Governance principles remain hollow if communities are consulted on AI features yet lack the institutional power to modify or refuse them (Section 7.3). Following Ostrom’s principle that those governed by operational rules must participate in changing them [44], transcending lock-in requires moving from unilateral rollouts to participatory governance. Platforms should launch AI pilots with community-negotiated success criteria, transparent evaluation disclosures, and explicit sunset clauses when trials fail, echoing standards for community-engaged research [71]. Beyond binary opt-outs, platforms can offer modular configurations, such as community-reviewed AI bridges or dedicated AI-free spaces, balancing community autonomy against commercial platform constraints.

## 7.5 Looking Ahead: Designing for Asking

If asking is the scarce contribution, CSCW and HCI can design for it. First, conversational tools can scaffold question formulation rather than intercepting curiosity privately, helping users refine vague problems into clear inquiries and routing unresolved, context-dependent questions to human peers [66]. Second, reputation systems designed to make contributions legible [52] should credit incisive questions that spark expert discussion, while platforms should treat such inquiries as vital primary inputs given how heavily generative models rely on community-authored archives [6, 26]. Third, researchers and platforms should establish shared evaluation and governance protocols, pairing pre-registered metrics of question supply and conversational depth with community-agreed criteria for testing AI features. These directions protect the stance our participants feared losing, sustaining online spaces where saying *“I don’t know”* in public remains worthwhile and keeps the cycle of generalized reciprocity alive for those willing to answer.

## 7.6 Limitations

*Design.* Our longitudinal panel includes three to four communities per archetype on a single platform, providing statistical power to detect large archetype-level differences but not subtle shifts or cross-platform generalizability. All behavioral estimates represent temporal associations rather than causal effects. Methodologically, the 2017 baseline was adopted following pre-trend diagnostics (Section 3.1.4), and the two baselines yield divergent posting estimates; moreover, the comments-per-post analysis, reference subreddits, and predictors of community decline were added as exploratory analyses after the initial protocol. Since Reddit activity counts aggregate all visible posts, we cannot separate human contributions from AI-generated posts, automated bots, or karma farming, nor did we directly measure community-level AI adoption rates or code individual posts for question difficulty.

*Sample and instruments.* Our survey captures a technically fluent, Q&A-adjacent sample composed largely of students and researchers, with few Chinese-language responses retained. In addition, the survey and interview samples are also not fully independent, as several interviewees were recruited through the survey. Finally, none of our interviewees were recruited directly from the modeled subreddits, although two participate in Reddit support or local communities, and our moderator findings draw on interviews with three moderators, which may affect the generalizability of our findings.

*Future work.* Table 10 in Appendix lists a test for each conjecture, to be run with a protocol fixed in advance and across more communities and platforms. Interviews with members and moderators of communities that declined and held within the same archetype could explain the divergence, and ADAPT principles such as provenance displays or community opt-outs need evaluation in deployed communities.

# 8 Conclusion

When we asked a veteran moderator what it would take to sustain his community in the age of generative AI, his answer was direct. The community needs senior professionals to ask harder questions, the platform needs to invest in making that happen, and, as he put it, “*we’re not pushing for that in any meaningful way*.” This paper investigated what human knowledge work remains in online knowledge communities once generative AI can supply routine answers. By combining longitudinal behavioral analysis across community archetypes with survey, interview, and platform governance records, we contribute an empirical account of how generative AI reshapes peer production, a theoretical reframing of collaborative bottlenecks, and a concrete design agenda for CSCW. Rather than triggering uniform collapse, generative AI decouples private help-seeking from public participation, hollowing out low-stakes questions while concentrating human effort on complex inquiries that demand verified sources, lived context, and social accountability. Across communities, members, and moderators, our findings point to the same scarce resource: the question itself. Sustaining online knowledge communities therefore requires designing sociotechnical systems that scaffold human question-asking, make content provenance visible, and align platform governance and economic incentives with the people who ask and answer.

The goal is thus not to preserve any particular community in its current form. We call to preserve the conditions under which human knowledge communities can exist: contribution recognized, expertise developed, and the people who sustain shared knowledge receiving something in return for their labor. The time to build that system is now, before the harder questions find no one left to answer them.

## Acknowledgments

Blinded for review.

## Acknowledgments of the Use of AI

We utilized large language model (LLM) tools in the preparation and revision of this manuscript. Specifically, Google Gemini was used strictly to assist with text polishing, grammar correction, and table formatting, while Anthropic Claude assisted during the revision phase with checking and debugging data analysis code. The core research ideas, experimental design, data analysis, and conclusions presented in this paper are the original work of the authors and were not generated by AI. All AI-assisted content and code checks were carefully reviewed, verified, and edited by all authors to ensure its accuracy. The authors assume full responsibility for the final content of this paper.

# A Survey Participant Demographics

Table 4. Survey participant demographics ($N = 172$).

| **Category** | **Response** | $n$ | % |
|---|---|---|---|
| Occupation | Student | 97 | 56.4 |
| | Researcher | 31 | 18.0 |
| | Developer / SWE | 18 | 10.5 |
| | Other | 26 | 15.1 |
| OKC experience | Under 6 months | 20 | 11.6 |
| | 6 months–1 year | 14 | 8.1 |
| | 1–2 years | 30 | 17.4 |
| | 3–5 years | 45 | 26.2 |
| | Over 5 years | 63 | 36.6 |
| Region | Asia | 67 | 39.0 |
| | Europe | 56 | 32.6 |
| | North America | 36 | 20.9 |
| | Other | 13 | 7.5 |
| AI tool use | Daily | 99 | 57.6 |
| | Weekly | 41 | 23.8 |
| | Monthly or rarely | 23 | 13.4 |
| | Never | 9 | 5.2 |

# B Survey Participant Flow

Table 5 reports the responses received and retained for each questionnaire version, alongside how many responses triggered each exclusion criterion (responses could fail multiple criteria). Most exclusions occurred in the Chinese version, where 75 of 109 responses took under 120 seconds.

Table 5. Survey responses received, excluded by criterion, and retained across questionnaire versions.

| | **English** | **SurveySwap** | **Interview** | **Chinese** | **Total** |
|---|---|---|---|---|---|
| Received | 43 | 77 | 35 | 109 | 264 |
| No consent | 1 | 1 | 0 | 5 | 7 |
| Under 120 seconds | 4 | 3 | 4 | 75 | 86 |
| Contradictory quality ratings | 0 | 2 | 4 | 53 | 59 |
| Identical answers to all attitude items | 0 | 1 | 0 | 12 | 13 |
| Fewer than 10 of 16 core items | 2 | 0 | 0 | 0 | 2 |
| No demographic items | 2 | 0 | 0 | 0 | 2 |
| Retained | 38 | 73 | 29 | 32 | 172 |

# C Survey Instrument

The survey was administered in English and Simplified Chinese; the English item wording is reproduced below. Free-text “please explain” prompts followed each behavioral-change item pair and are omitted for space.

## Block 1: Demographics and Platform Usage

- How often do you use AI tools? *(Daily / Weekly / Monthly / Rarely / Never)*
- What is your primary role in online knowledge community (OKC)?
- How many years of experience do you have in your primary role?
- In which region are you primarily based? (Optional)
- Which social Q&A platforms do you actively use? (Select all that apply)
- What motivates you to participate in social Q&A communities? (Select all that apply)

## Block 2: Behavioral Change (five-point frequency scale: Daily / Weekly / Monthly / Rarely / Never)

- How often do you visit social Q&A platforms? (Before / After you became proficient in using AI tools)
- How often do you answer others on social Q&A platforms (e.g., discussions, comments)? (Before / After)
- How often do you create content (e.g., ask questions, post blogs) on social Q&A platforms? (Before / After)
- Have you used AI tools to answer questions you would have previously posted on a social Q&A platform?
- How often have you consulted an AI before asking a question on a social Q&A platform?
- Now, when you have a problem, you tend to use… *(AI tools / Social Q&A platforms / Depends on the problem)*

## Block 3: Attitudes Toward AI-Generated Content in Community Contexts (1 = strongly disagree, 7 = strongly agree unless noted)

- To what extent do you trust AI-generated answers? (1 = not trust at all, 7 = trust completely)
- How would you rate/trust AI’s ability to summarize content? (1 = no trust at all, 7 = full trust)
- I believe that using AI tools makes content creation easier for me.
- I believe that using AI tools to assist with work summarization or content creation has no impact on originality.
- I can quickly identify AI-generated content in social Q&A communities.
- When I believe certain content is AI-generated, I will choose to ignore it.
- I do not want AI content from social Q&A communities to appear in my posts/interact with me.
- I trust AI-generated content in social Q&A communities.
- I think the quality of AI-generated content in social Q&A communities is high.
- I think AI-generated content in social Q&A communities is unoriginal.
- I believe AI-generated content in social Q&A communities has bias/ethical issues.
- I think AI-generated content should not exist in social Q&A communities.
- I believe AI-generated content in social Q&A communities enriches the community.
- I think the quality of AI-generated content in social Q&A communities is poor.
- The presence of AI-generated content in social Q&A communities would discourage me from posting content on the platform.
- In what ways have AI tools impacted your participation in social Q&A communities? (Select all that apply)
- Have you ever used AI tools to summarize your work?

## Block 4: Community Health and Sustainability (1–7 unless noted)

- How concerned are you about the potential decline of social Q&A communities due to the adoption of artificial intelligence? (1 = not at all concerned, 7 = very concerned)
- The prevalence of AI tools has reduced user engagement in social Q&A communities.
- The use of AI tools will lead to a decrease in original content/data.
- How important is it to maintain active social Q&A communities in the age of AI? (1 = not at all important, 7 = very important)
- Do you believe that a decline in social Q&A community engagement will negatively impact AI development due to reduced answers and data availability?
- Which strategies do you believe could help sustain social Q&A communities? (Select all that apply)
- How likely would you participate in a social Q&A community that integrates AI tools to assist (but not replace) human contributions? (1 = not at all likely, 7 = very likely)
- What role should community moderators play in sustaining social Q&A platforms? (Optional, open-ended)
- What additional ideas or strategies do you have for ensuring the long-term sustainability of social Q&A communities? (Optional, open-ended)

## Block 5: AI Trust Scale (12 items, 1–7)

Adapted from the Trust in Automation Scale [29], with the referent changed from “the system” to AI tools. Items: AI is deceptive; AI behaves in an underhanded manner; I am suspicious of AI’s intent, action, or outputs; I am wary of AI; I am confident in AI; AI has integrity; AI is reliable; I am familiar with AI; AI provides security; I can trust AI; AI’s actions will have a harmful or injurious outcome; AI is dependable.

# D Community Panel: Selection, Estimates, and Robustness

Table 6 lists every candidate community in the order fixed before outcome data were collected, with the inclusion decision. Table 7 gives each community’s estimates under the main model, Table 8 reports the archetype tests under each specification, and Figure 7 shows every series. The content profile used to check archetype assignments is in Supplementary Table S1.

Table 6. Candidate communities in the order fixed before outcome data were collected, and inclusion decisions (criteria in Section 3.1.1).

| Archetype | Candidate | Decision |
| --- | --- | --- |
| Topical Q&A | r/learnprogramming | Included (2020 mean posts/month: 5516) |
| Topical Q&A | r/techsupport | Included (2020 mean posts/month: 23554) |
| Topical Q&A | r/AskHistorians | Included (2020 mean posts/month: 6281) |
| Topical Q&A | r/excel | Included (2020 mean posts/month: 4052) |
| Topical Q&A | r/AskPhotography | Not used (four already included) |
| Learning | r/changemyview | Included (2020 mean posts/month: 3522) |
| Learning | r/DebateReligion | Included (2020 mean posts/month: 475) |
| Learning | r/TrueAskReddit | Excluded: 2020 mean $201 < 300$ |
| Learning | r/philosophy | Included (2020 mean posts/month: 1507) |
| Learning | r/PoliticalDiscussion | Included (2020 mean posts/month: 2202) |
| Social Support | r/Anxiety | Included (2020 mean posts/month: 8089) |
| Social Support | r/depression | Included (2020 mean posts/month: 20262) |
| Social Support | r/socialanxiety | Included (2020 mean posts/month: 2276) |
| Social Support | r/stopdrinking | Included (2020 mean posts/month: 6578) |
| Social Support | r/offmychest | Not used (four already included) |
| Content Generation | r/WritingPrompts | Included (2020 mean posts/month: 8685) |
| Content Generation | r/Showerthoughts | Excluded: discontinuity 2024-09, 2024-11, 2024-12 |
| Content Generation | r/itookapicture | Included (2020 mean posts/month: 14233) |
| Content Generation | r/Art | Excluded: discontinuity 2025-11 |
| Content Generation | r/Jokes | Included (2020 mean posts/month: 18179) |
| Affiliation | r/boston | Included (2020 mean posts/month: 2035) |
| Affiliation | r/toronto | Included (2020 mean posts/month: 2737) |
| Affiliation | r/london | Included (2020 mean posts/month: 2093) |
| Affiliation | r/HongKong | Included (2020 mean posts/month: 2206) |
| Affiliation | r/nyc | Not used (four already included) |

Table 7. Per-community change 24 months after December 2022 relative to the expected level (percent, 95% CI; 2017–2025 baseline with a pandemic indicator, month-of-year indicators, June and July 2023 protest indicators, Newey–West errors with four lags). Bold: interval excludes zero. Reference: eight general-interest subreddits used as a platform-wide comparison for responses per post.

| Community | Initiating posts | Responses | Responses per post |
|---|---|---|---|
| *Topical Q&A* | | | |
| r/learnprogramming | **−53 [−57, −49]** | **−55 [−61, −48]** | −3 [−13, +9] |
| r/excel | **−48 [−57, −36]** | **−31 [−40, −20]** | **+33 [+23, +44]** |
| r/techsupport | **−33 [−41, −23]** | −10 [−24, +8] | **+35 [+22, +49]** |
| r/AskHistorians | 0 [−7, +7] | **+21 [+7, +36]** | **+21 [+10, +33]** |
| *Social Support* | | | |
| r/socialanxiety | **−52 [−64, −37]** | **−50 [−61, −36]** | +5 [−12, +24] |
| r/Anxiety | **−35 [−48, −19]** | **−24 [−35, −12]** | **+17 [+1, +36]** |
| r/depression | −28 [−50, +2] | −10 [−38, +30] | **+25 [+19, +32]** |
| r/stopdrinking | −17 [−33, +2] | **−16 [−25, −5]** | +2 [−9, +14] |
| *Content Generation* | | | |
| r/itookapicture | **−60 [−70, −47]** | **−71 [−77, −64]** | **−28 [−41, −12]** |
| r/Jokes | **−45 [−54, −34]** | **−55 [−62, −48]** | **−19 [−34, 0]** |
| r/WritingPrompts | **−17 [−29, −2]** | **−24 [−38, −8]** | **−9 [−13, −5]** |
| *Learning & Perspective* | | | |
| r/philosophy | −18 [−48, +29] | **−44 [−54, −32]** | −32 [−56, +6] |
| r/PoliticalDiscussion | −2 [−36, +50] | −15 [−51, +46] | −14 [−41, +25] |
| r/DebateReligion | **+17 [+2, +35]** | +10 [−5, +27] | −6 [−22, +13] |
| r/changemyview | +21 [−8, +58] | **+31 [+15, +49]** | +8 [−12, +34] |
| *Affiliation* | | | |
| r/london | **−11 [−20, 0]** | −14 [−37, +17] | −4 [−23, +20] |
| r/boston | −8 [−19, +4] | −19 [−38, +4] | −12 [−27, +5] |
| r/HongKong | +4 [−66, +220] | −15 [−78, +230] | −19 [−37, +5] |
| r/toronto | +7 [−6, +21] | **−20 [−34, −4]** | **−26 [−32, −19]** |
| *Outside the panel* | | | |
| r/photography | +12 [−1, +27] | **+81 [+62, +102]** | **+61 [+39, +87]** |
| *Reference* | | | |
| r/pics | −8 [−30, +20] | **+64 [+9, +147]** | **+80 [+33, +143]** |
| r/funny | −7 [−35, +33] | **−60 [−72, −43]** | **−57 [−63, −50]** |
| r/aww | **−59 [−75, −31]** | **−69 [−81, −48]** | **−24 [−32, −16]** |
| r/gaming | **−64 [−74, −50]** | **−41 [−56, −21]** | **+62 [+15, +129]** |
| r/movies | −2 [−14, +12] | **−15 [−25, −4]** | −14 [−30, +6] |
| r/todayilearned | **+34 [+13, +60]** | **+29 [+3, +60]** | −4 [−13, +5] |
| r/worldnews | **−27 [−43, −7]** | **−67 [−77, −52]** | **−54 [−65, −42]** |
| r/mildlyinteresting | −21 [−38, +1] | **−34 [−43, −23]** | **−17 [−29, −2]** |

Table 8. Archetype tests under each specification. $\eta^2$: share of between-community variance explained by archetype (about .22 under random labels). $p_F$: permutation $p$-value (20,000 relabelings). $p_{\mathrm{QA}}$: one-sided permutation $p$-value that Topical Q&A communities declined more in posts and responses, and gained more in responses per post, than the other archetypes. Kruskal–Wallis permutation tests gave the same conclusions.

| | **Initiating posts** | | | **Responses** | | | **Responses per post** | | |
|---|---|---|---|---|---|---|---|---|---|
| **Specification** | $\eta^2$ | $p_F$ | $p_{\mathrm{QA}}$ | $\eta^2$ | $p_F$ | $p_{\mathrm{QA}}$ | $\eta^2$ | $p_F$ | $p_{\mathrm{QA}}$ |
| Main (2017–2025, pandemic indicator) | 0.55 | 0.022 | 0.120 | 0.36 | 0.154 | 0.559 | 0.64 | 0.005 | 0.006 |
| Main, without r/HongKong | 0.53 | 0.037 | 0.135 | 0.35 | 0.189 | 0.573 | 0.63 | 0.010 | 0.009 |
| Pandemic months excluded | 0.54 | 0.023 | 0.108 | 0.37 | 0.139 | 0.546 | 0.61 | 0.009 | 0.007 |
| Newey–West, 12 lags | 0.55 | 0.020 | 0.115 | 0.36 | 0.157 | 0.553 | 0.64 | 0.004 | 0.006 |
| Break at Nov. 2022 | 0.54 | 0.025 | 0.131 | 0.34 | 0.175 | 0.546 | 0.62 | 0.007 | 0.010 |
| Window ends Oct. 2024 | 0.50 | 0.035 | 0.258 | 0.43 | 0.080 | 0.653 | 0.59 | 0.012 | 0.020 |
| Protocol baseline (2020–2025) | 0.15 | 0.686 | 0.245 | 0.14 | 0.728 | 0.646 | 0.43 | 0.085 | 0.018 |

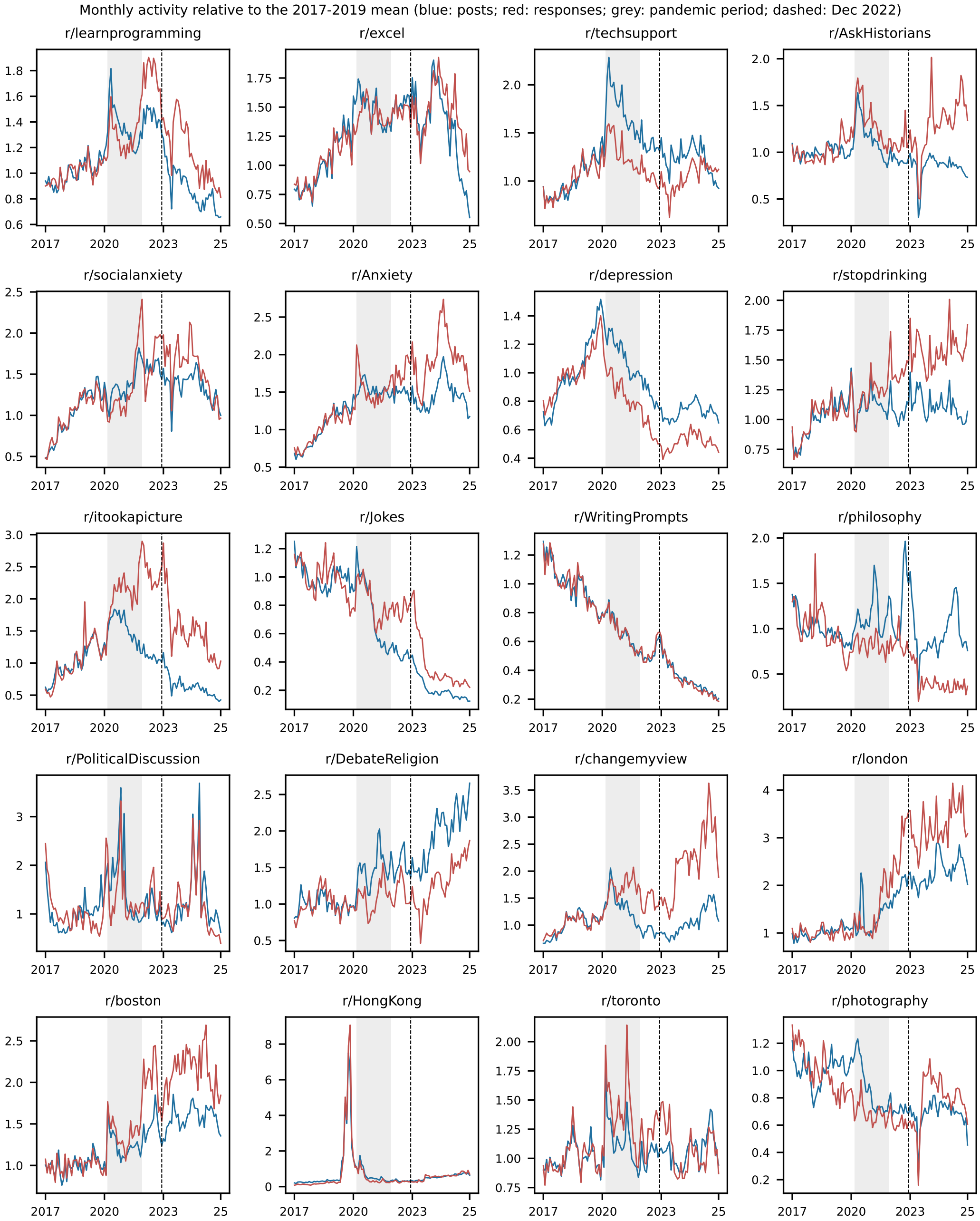

Fig. 7. Monthly activity in every community, January 2017–December 2025, relative to the community’s 2017–2019 mean. Blue: initiating posts; red: responses; grey band: pandemic period (March 2020–December 2021); dashed line: December 2022.

# E Evidence Alignment

Table 9 maps each finding to its data source, the population it describes, its evidential status, and its main caveat.

Table 9. Summary of findings and their evidential status. *Direct*: observed in the data for the stated population. *Account*: reported by interview participants. *Interpretation*: the authors’ reading across sources. *Proposal*: a design idea not yet evaluated.

| Finding | Source | Population | Status | Main caveat |
| --- | --- | --- | --- | --- |
| RQ1: Posting fell in Content Generation, Topical Q&A, and Social Support communities and held in Learning and Affiliation communities; comments did not differ by archetype | Activity data | 19 subreddits | Direct (association) | Not causal; 3–4 communities per archetype; baseline chosen after a diagnostic |
| RQ1: Each remaining post in Topical Q&A communities drew more replies | Activity data; 8 reference subreddits | 19 subreddits | Direct (association) | Added after the protocol; question difficulty not measured |
| RQ1: Within archetypes, communities diverged by the kind of question they serve | Activity data | 19 subreddits | Interpretation | Post hoc reading; task-level substitutability not measured |
| RQ1: Members visit less and need to ask less; answering unchanged | Survey | 172 respondents, mostly students and researchers | Direct (self-report) | Retrospective comparison with a self-defined baseline |
| RQ2: Routine questions go to AI; questions that need verification, context, or accountability stay with people | Survey; interviews | Survey sample; Q&A-adjacent interviewees | Direct; account | Q&A-adjacent population |
| RQ2: Trust in AI as a personal tool exceeds trust in AI content in communities | Survey; interviews | Survey sample | Direct; account | Single items with different response formats |
| RQ2: Creators most skeptical, viewers most accepting | Interviews | 13 participants | Account | Three to six participants per role |
| RQ3: Preference for moderation, specialization, labels, and separate AI spaces over AI integration | Survey, including open-ended items | Survey sample | Direct (stated preference) | 38% also endorsed AI integration; preferences are not outcomes |
| RQ3: Moderators report new work, divergent views of detection, and little influence on platform AI decisions | Interviews; public meta-discussions | 3 moderators, mostly Stack Exchange | Account (exploratory) | No moderator from the modeled subreddits; saturation not claimed |
| ADAPT design agenda | All of the above | — | Proposal | Not implemented or evaluated |

## F Conjectures for Future Testing

Table 10 formalizes the three interpretive mechanisms discussed in Section 7.1 as testable conjectures paired with concrete empirical tests that could refute them.

Table 10. Conjectures about what moves to AI and what stays, with tests that could refute them. Each is consistent with our results, and none is established by them.

| Conjecture | Observations that suggest it | Prediction | Test that could refute it |
| --- | --- | --- | --- |
| Task substitutability | Novice coding (−53%) and formula help (−48%) lost more posts than machine-specific diagnosis (−33%) and sourced history (0%); S53, S169, P12, and P13 placed AI’s reach in the kind of question | The more of a community’s pre-2022 questions a chatbot can fully answer, the larger its decline in posting | Raters blind to outcomes score samples of pre-2022 posts on whether a chatbot could fully answer them; no negative association with post change would refute it |
| Harder remaining questions | Replies per post rose in three Topical Q&A communities (+21% to +35%) while falling in the reference subreddits; Quinn and Gutt on Stack Overflow [49]; P12 on hard questions | Questions posted after 2022 are rated harder than earlier questions in the same community | Blind difficulty ratings of matched pre- and post-2022 questions; no increase would refute it |
| Conversation with people | Posting held in debate (+8%) and local (−2%) communities; communities whose posts drew more replies in 2021 held their posting ($\rho = +.68$); P7 asks people “when I want to know if it actually works” | Within any community, posts that seek interaction hold up better than posts that seek information | Code posts in mixed communities as seeking information or interaction and compare their change; no difference would refute it |

## G Cases Outside the Panel

*UX Stack Exchange.* UX.SE data begin in 2020, so its model uses the 2020–2025 window. Questions rose at December 2022 (level change +0.45 log points, $p < .001$) and then declined faster than before (slope change −2.6% per month, $p < .001$), leaving questions 17% below the expected level after 24 months, an interval that includes zero ($[-32, 2]$). Answers followed the same shape (−9% $[-25, 11]$). This is a short rise followed by a continued decline, with no immediate drop of the kind reported for Stack Overflow [11, 49], so we no longer contrast the two sites. Two non-AI accounts of the long decline are available: P12 attributed it to a shrinking supply of junior UX practitioners, and Wu et al. show that relations between Stack Exchange and its contributors had been deteriorating for years before the 2023 strike [70]. Counts come from the archive dump until March 2024 and from the Stack Exchange API afterwards; adding an indicator for the API period left the estimates unchanged (source term −0.001 log points, $p = .998$).

*r/photography.* Under the main model, posts were 12% above the expected level ($[-1, 27]$) and responses 81% above ($[62, 102]$). Image generators became available months before ChatGPT, so December 2022 is a weak reference point for this community, and we do not attribute the estimate to generative AI.

*r/ChangeMyView and the covert experiment.* A covert LLM experiment ran on r/ChangeMyView from November 2024 to March 2025 [27, 50]. In the window ending October 2024, before the experiment, posts were 13% above the expected level ($[-12, 45]$) and responses 48% above ($[26, 75]$), similar to the full window. Our counts cannot show whether other undisclosed AI accounts contributed to activity.

# H Multiple-Comparison Corrections for Survey Group Comparisons

Table 11 reports Holm–Bonferroni and Benjamini–Hochberg FDR-corrected $p$-values [5] for the eight Mann-Whitney comparisons between daily and non-daily AI users (see Section 5.4).

Table 11. Multiple-comparison corrections for the eight Mann-Whitney $U$ tests, daily ($n = 99$) vs. non-daily ($n = 73$) AI users. $p_{\text{raw}}$ = uncorrected two-sided $p$-value; $p_{\text{Holm}}$ = Holm–Bonferroni-adjusted; $p_{\text{FDR}}$ = Benjamini–Hochberg-adjusted. Bold indicates significance at $\alpha = .05$ under the given correction.

| **Item** | $p_{\text{raw}}$ | $p_{\text{Holm}}$ | $p_{\text{FDR}}$ |
| --- | --- | --- | --- |
| Willing to participate in AI-integrated community | .0032 | **.0194** | **.0086** |
| Trust AI content in Q&A contexts | .0134 | .0537 | **.0215** |
| AI content is unoriginal | .0014 | **.0108** | **.0086** |
| Prefer AI not in posts | .0028 | **.0194** | **.0086** |
| AI has reduced engagement | .4504 | .4504 | .4504 |
| Concerned about community decline | .0383 | .0792 | **.0438** |
| AI discourages own posting | .0067 | **.0337** | **.0135** |
| Active communities important | .0264 | .0792 | **.0352** |